\documentclass[a4paper]{article}

\usepackage[inline]{enumitem}
\usepackage{amsmath}
\usepackage{amsthm}
\usepackage{amssymb}
\usepackage{mathtools}
\usepackage{graphicx}
\usepackage{xspace}
\usepackage{microtype}
\usepackage{booktabs}
\usepackage{multirow}
\usepackage{makecell}
\usepackage{subfig}
\usepackage{stmaryrd}
\usepackage{todonotes}
\usepackage{authblk}
\usepackage{algorithm}
\usepackage{algpseudocode}

\usepackage[backend=biber, style=numeric, doi=true, url=false]{biblatex}
\newtheoremstyle{pnasthm}{\topsep}{\topsep}{\itshape}{0pt}{\sffamily\small\bfseries\itshape}{.}{.5em}{\thmname{#1}\thmnumber{ #2}\thmnote{ (#3)}}
\newtheoremstyle{pnasdef}{\topsep}{\topsep}{\normalfont}{0pt}{\sffamily\small\bfseries\itshape}{.}{.5em}{\thmname{#1}\thmnumber{ #2}\thmnote{ (#3)}}
\theoremstyle{pnasthm}
\newtheorem{theorem}{Theorem}
\theoremstyle{pnasdef}
\newtheorem{definition}{Definition}
\newtheorem{example}{Example}

\usepackage{tikz}
\usetikzlibrary{positioning,arrows.meta,fit,backgrounds,calc,shapes.geometric,shapes.symbols,automata}

\newcommand{\HOAX}{\textsc{Hoax}\xspace}
\newcommand{\MABOSS}{{MaBoSS}\xspace}

\newcommand{\PR}{\mathrm{Pr}}
\newcommand*{\CDF}{\mathit{CDF}}
\newcommand{\Fin}{\mathrm{Fin}}
\newcommand{\Inf}{\mathrm{Inf}}
\newcommand*{\St}{\mathit{St}}

\DeclarePairedDelimiter{\card}{\lvert}{\rvert}

\title{Efficient Simulation and Monitoring of Boolean Networks with Weighted Asynchrony}

\author{Luca Di Stefano}

\affil{TU Wien, Institute of Computer Engineering, Vienna, Austria}
\date{}

\begin{document}
\maketitle

\begin{abstract}
Simulations of Boolean networks often assume a
fully asynchronous update mode, where a single unstable variable is
selected uniformly at random and then updated at each step of the trajectory.
We propose a taxonomy of weighted mixed asynchronous semantics where 
multiple updates are possible, and the probability of each variable update is proportional to a fixed weight.
Our taxonomy allows for both eager semantics, where at least one variable changes value
after every transition, and lazy semantics, which allow for transitions with no change.
We prove that instantiations of eager mixed semantics can exactly replicate the synchronous update mode and approximate fully asynchronous trajectories; similarly, lazy mixed semantics approximate continuous-time dynamics that may be obtained through kinetic Monte Carlo methods.
Then, we propose efficient algorithms for these semantics, which sample from the (exponentially large) successor set with a single random draw, avoiding full enumeration.
We experimentally find these algorithms consistently faster than existing discrete-time tools, with speedups approaching or exceeding an order of magnitude on larger networks.
Lastly, we present a symbolic technique to determine, when possible, whether all infinite-length trajectories rooted in an arbitrary
network state will visit a subspace of interest infinitely often.
We call this technique \emph{monitoring}, borrowing from a similar concept in runtime verification.
The subspace of interest need not be a trap space or attractor, and our technique supports both fully asynchronous and mixed update modes, under either eager or lazy semantics.

\end{abstract}

\section{Introduction}
A Boolean network is a collection of Boolean variables, %
each paired with an \emph{update function} that computes its next value based on the current state of the network.
Boolean networks are commonplace in systems biology, having been used to model
gene regulatory networks~\cite{kauffman_homeostasis_1969,thomas_boolean_1973},
drug resistance mechanisms~\cite{gomez_tejeda_zanudo_network_2017}, and
cell cycles~\cite{DBLP:conf/ismb/FaureNCT06,DBLP:journals/bmcbi/FaureCCT07},
among other applications.
Typically, Boolean networks are analyzed under either a \emph{synchronous} semantics that applies all update functions repeatedly, or a \emph{(fully) asynchronous} one where only a single variable is updated at each time step~\cite{DBLP:journals/bioinformatics/GargCXMM08}.
A \emph{mixed} (or \emph{generalized asynchronous}) update mode, instead,
allows any number of variables to be updated at any given step, 
and hence subsumes both synchronous and fully asynchronous modes.

Research interest and tool support for mixed update modes are limited.
Instead, alternative models such as \emph{most permissive} (MP) semantics have been proposed that over-approximate fully asynchronous quantitative dynamics, by allowing variables to react to \emph{transient} values of other variables that may be observed during concurrent or interleaved updates~\cite{pauleve_reconciling_2020}.
MP semantics enables efficient algorithms for some network properties, such as reachability, but its trajectories are harder to reconcile with the intuitive behaviour of asynchronous update modes.
In contrast, mixed semantics yield trajectories that are easy to interpret, but may induce at every step a number of successors that is exponential in the number of fully asynchronous successors of the current state. Historically, this fact has been an obstacle to efficient simulation procedures.

In this work, we present a procedure to simulate mixed updates efficiently.
The procedure generalizes to \emph{weighted} updates: that is, we may assign to each update function a likelihood of being invoked, and these likelihoods affect the choice of successor state.
We consider both \emph{lazy} updates, i.e., we allow the network to remain in a certain state after a simulation step, even when variable changes are possible, and \emph{eager} updates, which force at least one variable to change at every step.
To justify the usefulness of mixed-update trajectories,
we prove that eager semantics may approximate fully asynchronous trajectories for small weights, and furthermore show that lazy trajectories approximate the continuous-time behaviour of networks simulated through kinetic Monte Carlo methods when updates correspond to small time steps.

Our procedure may be conceptualized as a walk down a decision tree where each leaf is a successor state and the weights of the tree encode the cumulative distribution function (CDF) of the successor relation; the walk is driven by a single value sampled from a uniform pseudo-random number generator (PRNG). 
However, the decision tree need not be concretised, which would be unfeasible for mixed semantics.
Rather, if we assume a canonical ordering of its leaves, we can always reconstruct the tree ``on the fly'', materializing only the nodes necessary to the descent.
Simple reasoning on the interaction graph of the network, aided by memoization, provides additional speedup.
We first describe the procedure for lazy updates, and then show that supporting eager semantics comes at essentially no additional computational cost.

Lastly, we demonstrate and prototype a \emph{monitoring} technique for simulated Boolean networks.
Our problem statement for monitoring is the following: upon reaching a network state, can we definitely conclude that \emph{every} infinite trajectory of the network rooted in that state will visit a fixed set of states \emph{infinitely} often?
We call this a monitoring problem because it has close similarities to process monitoring in the context of runtime verification~\cite{DBLP:journals/tosem/BauerLS11}: in fact, our technique adapts a previous algorithm targeting symbolic automata~\cite{DBLP:conf/rv/Stefano25}, and introduces symbolic reasoning over the network's interaction graph and transition relation to deal with the complex dynamics of Boolean networks.
The algorithm is \emph{best-effort} because it may not be able to give a final verdict in a certain state, and we may need the simulation to evolve to a different state to draw a conclusion.
However, some cases allow the same algorithm to signal that a conclusive answer may \emph{never} be reached, and hence further monitoring is not needed.

\section{Background}\label{sec:background}

\paragraph*{Notation}
We denote by $\mathcal{U}[0,1)$ the uniform probability distribution over $[0,1)$.
We use $\card{S}$ for the cardinality of set $S$. We denote an interval
$\{x \in \mathbb{R} \mid a < x \leq b\}$ by $(a,b]$, and vice versa
$[a, b) = \{ x \in \mathbb{R} \mid a \leq x , b\}$.

\begin{definition}[Boolean network; interaction graph]
A Boolean network $B=(X, f)$ is a collection of $n$ Boolean variables $X = \{ x_1, \ldots, x_n \}$, each equipped with an \emph{update function} $f_1, \ldots, f_n$.
A \emph{state} of a Boolean network is an assignment to $X$, i.e.,
a function $x : X \to \{0,1\}$.
The set of all possible states of $B$ is called its \emph{state space}, denoted by $\mathcal{S}(B)$.
Each update function $f_i$ takes a state as input and returns a Boolean.

The \emph{interaction graph} of a network is a directed graph $(X, E)$ with one node for each variable and 
an edge $x_i \to x_j$ whenever $x_i$ appears in the update function of $x_j$.
\end{definition}

For a network $B = (X, f)$, we may interchangeably use $\card{B}$ and $\card{X}$ to denote the number of variables in $B$.

\begin{definition}[Synchronous target; steady state]
The synchronous semantics of a network $B = (X, f)$
is a transition system over $\mathcal{S}(B)$ where
a transition $x\to x'$ exists if and only if
$x' = f(x) = (f_1(x), \ldots, f_{\card{B}}(x))$;
$f(x)$ is called the \emph{synchronous target} of $x$.
A state $x$ such that $f(x) = x$ is called a \emph{steady state} of~$B$.
\end{definition}

\begin{definition}[Unstable set; asynchronous targets]
Let $x$ be a state in a network $B=(X,f)$.
Then the \emph{unstable set} of $x$, denoted by $U(x)$, is the set of indices $i$ for which $f_i(x) \neq x_i$,
that is, the indices of all variables that \emph{may} change once the network leaves $x$.
These are also called the \emph{unstable indices} of $x$.
For each $i \in U(x)$, we denote by $x^i$ the state such that $x^i_i = f_i(x)$, 
and $i\neq j$ $x^i_j = x_j$ for all $i\neq j$.
These are called the (fully) \emph{asynchronous targets} of $x$.
\end{definition}

\newcommand*{\Tail}{\mathit{tail}}
\begin{definition}[Lexicographical ordering]
For a vector $x \in \mathbb{R}^n$, $n>1$, let $\Tail(x)=(x_2,\ldots, x_n)$.
For two vectors $x \in \mathbb{R}^n$, $x' \in \mathbb{R}^m$, $n,m \geq 1$,
we say that 
$x$ precedes $x'$ lexicographically
$(x\prec x')$ if and only if one of the following holds:
\begin{enumerate*}[label=(\roman*)]
    \item $x_1 < x'_1$;
    \item $n<m$ and $x_i=x'_i$ for $i=1,\ldots,n$; or
    \item $n,m>1$, $x_1 = x'_1$, and $\Tail(x) \prec \Tail(x')$.
\end{enumerate*}

\end{definition}

\begin{definition}[Hamming distance]
Given two vectors $x, x'$ of same dimension, their Hamming distance $d_H(x, x')$ is the number of indices $i$ such that $x_i \neq x'_i$.
\end{definition}

\begin{definition}[Total Variation Distance]
Let $P,Q$ be two probability distributions over the same countable set.
Then their \emph{total variation distance} $\delta(P,Q)$ is the largest difference between the probabilities that $P$ and $Q$ assign to the same event:
$\delta(P,Q) = \frac{1}{2}\sum_x | P(x)-Q(x)|$.
\end{definition}

\begin{definition}[Discrete-Time Markov Chain (DTMC)]
A DTMC $M$ is a sequence of random variables $X_1, X_2,\ldots$ with the \emph{Markov property}, i.e.,
for every $i$, the value of $X_{i+1}$ depends only on the value of $X_i$.
The possible values that the variables of $M$ can take are called the \emph{states} of $M$.
A DTMC is \emph{time-homogeneous} if, for every two states $s, s'$, the probability $\Pr(X_{i+1} = s' \mid X_i = s)$ is independent of $i$.
It is convenient to represent such a DTMC as a labelled directed graph over states, where each transition $x\to x'$ is labelled by its probability $\Pr(X_{i+1} = x' \mid X_i = x)$.
\end{definition}

\begin{definition}[Continuous-Time Markov Chain (CTMC)]
A CTMC $M$ is a family of random variables $X(t)$, $t \in [0, \infty)$, with the Markov property, i.e., at any time $t$ and given the chain's history $(X(s))_{s\leq t}$, the distribution or $X(t')$ at any time $t'>t$ depends only on $X(t)$.

A time-homogeneous CTMC that takes values in a countable set of states is characterized by a \emph{rate matrix} $Q$ where for every pair of states $i\neq j$, the entry $Q_{ij}\geq 0$ represents the \emph{transition rate} from $i$ to $j$, and 
$Q_{ii} = - \sum_{j\neq i} Q_{ij}$, so that every row of $Q$ sums to zero.
\end{definition}

\begin{definition}[Continuous-time semantics]\label{def:ctmc-bn}
Let $B$ be a Boolean network and $\lambda \in \mathbb{R}_{>0}^{\card{B}}$ a vector of positive rates.
Then, the \emph{continuous-time} semantics of $B$ is a CTMC $X$ with a rate matrix $Q$
such that
$Q(x,x^i)=\lambda_i$ for $i \in U(x)$, 
$Q(x,x) = -\sum_{i \in U(x)} Q(x,x^i)$,
and $Q(x,x')=0$ everywhere else.

For a fixed time step $h>0$, the distribution of $X(t+h)$ given $X(t)$ is governed by
the transition matrix $\exp(hQ) = I + hQ + (hQ)^2/2! + \ldots$.
\end{definition}

\begin{definition}[Subspaces]
Let $B=(X,f)$ be a network and
$m : X \rightharpoonup \{0,1\}$ a partial assignment to its variables.
We may also call $m$ a \emph{pattern}; the set of variables on which $m$ is defined is called its \emph{domain}, denoted by
$\mathrm{dom}(m)$.
Then, $m$ induces the \emph{subspace} $B_m = \{ x \in \mathcal{S}(B) \mid \forall i \in \mathrm{dom}(m). x_i = m_i \}$.
We say that $\card{\mathrm{dom}(m)}$ is the \emph{codimension} of the subspace $B_m$, denoted by $\mathrm{codim}(B_m)$.
\end{definition}

\begin{definition}[Acceptance conditions; monitoring]
Given a set of states $S$ in a transition system $T$,
a (B\"uchi) \emph{acceptance condition}  $\Inf(S)$  is a property of infinite paths in $T$ (\emph{executions}) that characterizes the set of executions that visit at least one state of $S$ infinitely many times~\cite{buechi_symposium_1966}.
We write $u \models \varphi$ whenever an execution $u$ satisfies an acceptance condition $\varphi$.

The \emph{monitoring} problem considers a finite path $u$ in $T$ and a condition $\varphi$
and asks whether all infinite executions starting with $u$ satisfy $\varphi$.
\end{definition}

\begin{definition}[Good, bad, ugly prefixes; monitorability]
Let $u$ be a finite path in a transition system $T$. Let $uv$ be a finite path obtained by extending $u$ with a finite suffix $v$; and let $uw$ be an infinite path obtained by extending $u$ with an infinite suffix $w$.
We say that $u$ is a good prefix for $\varphi$ if $uw \models \varphi$ for every infinite suffix $w$;
$u$ is a bad prefix for $\varphi$ if $uw \not\models \varphi$ for every $w$;
lastly, $u$ is an \emph{ugly} prefix for $\varphi$ if, for every finite suffix $v$, $uv$ is neither good nor bad~\cite{DBLP:journals/tosem/BauerLS11}.
We say that $\varphi$ is \emph{monitorable} in $T$ iff no finite path in $T$ is an ugly prefix for it~\cite{DBLP:conf/fm/PnueliZ06}.
\end{definition}

\section{Weighted Semantics for Boolean Networks}\label{sec:wms}

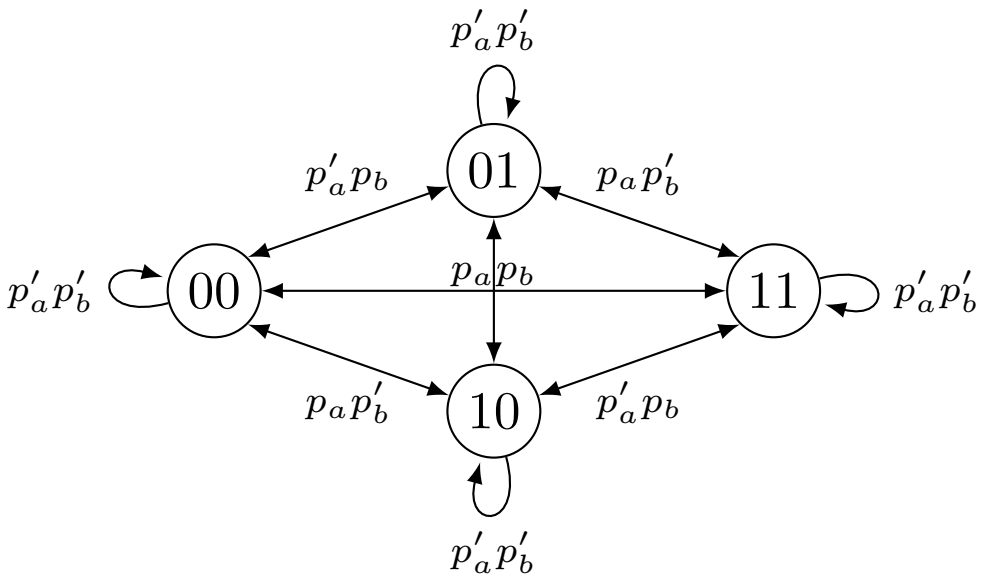
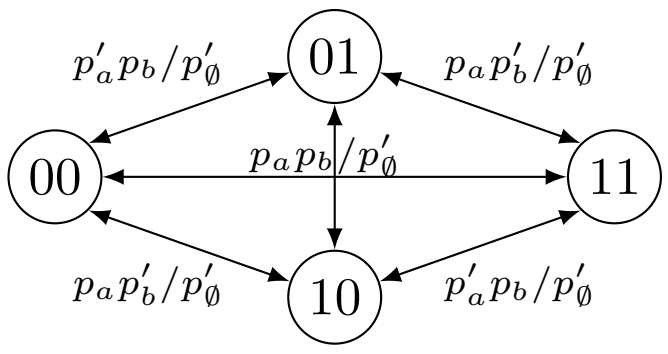
\begin{figure*}

\centering
\subfloat[Lazy semantics.\label{fig:dtmc:stuttering}]{%
\begin{tikzpicture}
\node[circle, draw, inner sep=2pt] (a0b0) {$00$};
\node[circle, draw, inner sep=2pt, above right=1em and 4em of a0b0] (a0b1) {$01$};
\node[circle, draw, inner sep=2pt, below right=1em and 4emof a0b0] (a1b0) {$10$};
\node[circle, draw, inner sep=2pt, above right=1em and 4em of a1b0] (a1b1) {$11$};

\draw (a0b1) edge[<->,>=latex] node[pos=0.5,yshift=9pt] {\scriptsize$p_a p'_b$} (a1b1.north west) ;
\draw (a0b1) edge[<->,>=latex] node[pos=0.5,yshift=9pt] {\scriptsize$p'_a p_b$} (a0b0.north east) ;

\draw (a1b0) edge[<->,>=latex] node[pos=0.5,yshift=-8pt] {\scriptsize$p'_a p_b$} (a1b1.south west) ;
\draw (a1b0) edge[<->,>=latex] node[pos=0.5,yshift=-8pt] {\scriptsize$p_a p'_b$} (a0b0.south east) ;

\draw[double, ->, >=latex] (a0b0) edge[<->,>=latex] node[pos=0.5,yshift=3pt] {\scriptsize$p_a p_b$} (a1b1) ;
\draw[double, ->, >=latex] (a1b0) edge[<->,>=latex] (a0b1) ;

\draw[->, >=latex] (a0b0) edge[loop left] node {\scriptsize$p'_a p'_b$} (a0b0);
\draw[->, >=latex] (a1b1) edge[loop right] node {\scriptsize$p'_a p'_b$} (a1b1);
\draw[->, >=latex] (a1b0) edge[loop below] node {\scriptsize$p'_a p'_b$} (a1b0);
\draw[->, >=latex] (a0b1) edge[loop above] node {\scriptsize$p'_a p'_b$} (a0b1);

\end{tikzpicture}}
\hspace*{4em}
\subfloat[Eager semantics. $p'_{\emptyset} \mathord{=} 1 \mathord{-}p'_a p'_b$.\label{fig:dtmc:stutter-free}]{%
\begin{tikzpicture}
\node[circle, draw, inner sep=2pt] (a0b0) {$00$};
\node[circle, draw, inner sep=2pt, above right=1em and 4em of a0b0] (a0b1) {$01$};
\node[circle, draw, inner sep=2pt, below right=1em and 4emof a0b0] (a1b0) {$10$};
\node[circle, draw, inner sep=2pt, above right=1em and 4em of a1b0] (a1b1) {$11$};

\draw (a0b1) edge[<->,>=latex] node[pos=0.7,yshift=11pt] {\scriptsize$p_a p'_b/p'_\emptyset$} (a1b1.north west) ;
\draw (a0b1) edge[<->,>=latex] node[pos=0.7,yshift=11pt] {\scriptsize$p'_a p_b/p'_\emptyset$} (a0b0.north east) ;

\draw (a1b0) edge[<->,>=latex] node[pos=0.7,yshift=-10pt] {\scriptsize$p_a p'_b/p'_\emptyset$} (a0b0.south east) ;
\draw (a1b0) edge[<->,>=latex] node[pos=0.7,yshift=-10pt] {\scriptsize$p'_a p_b/p'_\emptyset$} (a1b1.south west) ;

\draw (a0b0) edge[<->,>=latex] node[pos=0.48,yshift=4pt] {\scriptsize$p_a p_b/p'_\emptyset$} (a1b1) ;
\draw (a1b0) edge[<->,>=latex] (a0b1) ;

\draw[opacity=0] (a1b0) edge[loop below] node {\scriptsize\phantom{$p'_a p'_b/p'_\emptyset$}} (a1b0);

\end{tikzpicture}}

\caption{DTMCs for a network 
with variables $a,b$ and updates $f_a(x)=\neg x_a$, $f_b(x)=\neg x_b$,
under different weighted mixed semantics modulo $(p_a, p_b)$.
We write $p'_i$ for $1-p_i$.
}\label{fig:dtmc}
\end{figure*}

In this section, we introduce 
lazy and eager variants of weighted mixed semantics for Boolean networks.
We call \emph{weighted} any probabilistic semantics
where transition probabilities are proportional to a vector $p$ of \emph{weights}
assigned to variables affected by the transition.
In other words, each weight $p_i$ captures the likelihood that variable $x_i$
is updated after a transition.

Under our definition of mixed updates, these weights are directly interpreted as probabilities,
and hence it makes sense to assume that they are always picked from the real interval $(0,1]$.
We assume that all weights are strictly positive because a variable $x_i$
with $p_i=0$ would never change value throughout any trajectory.

\begin{definition}[Lazy mixed weighted semantics]
Let $B = (X,f)$ be a Boolean network and let $p \in (0,1]^{\card{B}}$.
The lazy mixed semantics of $B$ modulo $p$ is a DTMC
over $\mathcal{S}(B)$;
for each pair of states $x, x'$,
we let $U' = \{ i \mid x_i \neq x'_i  \}$
and the transition $(x, x')$ has probability $\prod_{i \in U'}p_i  \prod_{i \in U(x)\setminus U'} (1-p_i)$ if $U'\subseteq U(x)$, 0 otherwise.
We denote this probability by $\mathrm{Pr}_p(x \to x')$: we omit the subscript $p$ when it is clear from context.
\end{definition}

In the following, we use the term \emph{stuttering transition} to indicate a transition $x \to x$.
For instance, we call $\mathrm{Pr}_p(x \to x)$ the probability that a network's trajectory \emph{stutters} in $x$. This probability is $1$ if and only if $x$ is a steady state, but in general
it may be non-zero for any state of the network.

\begin{definition}[Eager mixed weighted semantics]
Let $B = (X, f)$ be a Boolean network,
$p \in (0,1]^{\card{B}}$.
Then, the eager mixed semantics of $B$ modulo $p$ is a DTMC
over $\mathcal{S}(B)$ with probabilities $\Pr^+$ such that:
\begin{enumerate*}[label=(\roman*)]
    \item For every state $x$, $\mathrm{Pr}^+(x \to x)$
    is $1$ if and only if $\Pr(x\to x)=1$, and $0$ otherwise;
    \item For two distinct states $x, x'$ such that $\Pr(x\to x)<1$,
    the probability of a transition from $x$ to $x'\neq x$
    is $\mathrm{Pr}^+(x \to x') = \frac{\mathrm{Pr}(x \to x')}{1-\Pr(x\to x)}$, i.e.,
    the probability in the lazy semantics conditioned on the fact that the trajectory does not stutter.
\end{enumerate*}
\end{definition}

That is, we remove all stuttering transitions except those in steady states.
For consistency, let us also define a fully asynchronous update mode
where the probability of each transition $x\to x^i$ is also proportional
to $p_i$.

\begin{definition}[Fully asynchronous weighted semantics]
Let $B=(X,f)$ be a Boolean network.
Its fully asynchronous weighted semantics of modulo $p \in (0,1]^{\card{B}}$
is a DTMC over $\mathcal{S}(B)$ 
with transition probabilities $\Pr^{(1)}$ such that:
\begin{enumerate*}[label=(\roman*)]
\item For every state $x$, $\mathrm{Pr}^{(1)}(x \to x)$
    is $1$ if and only if $\Pr(x\to x)=1$, and $0$ otherwise;
\item $\Pr^{(1)}(x\to x^i) = p_i / \sum_{j \in U(x)} p_j$;
\item $\Pr^{(1)}(x\to x') = 0$ for every other pair $x,s'$.
\end{enumerate*}
\end{definition}

\begin{example}\label{ex:2bit}
Fig.~\ref{fig:dtmc} shows the weighted semantics of
a simple network with
$X=\{a,b\}$,
$f_a(x) = \neg x_a$,
and
$f_b(x) = \neg x_b$,
modulo a vector of weights $p = (p_a, p_b) \in (0,1]^2$.
In both figures we use $p'_i$ as shorthand for $1-p_i$.
In the lazy semantics (Fig.~\ref{fig:dtmc:stuttering}),
each state has a probability $p_\emptyset = p'_a p'_b$ of not changing after a transition.
In the eager DTMC (Fig.~\ref{fig:dtmc:stutter-free}), instead,
those transitions are missing and in every state the probabilities of remaining
transitions are conditioned on the probability of not stuttering, which is
$p'_0 = 1 - p'_a p'_b$.
Both semantics
subsume the synchronous dynamics via transitions
$00\leftrightarrow 11$ and 
$01 \leftrightarrow 10$,
and the fully asynchronous update mode
via all other non-stuttering transitions.
\end{example}

\subsection*{Relation to other discrete-time update modes}
We can now prove that an eager weighted semantics may reproduce or approximate other update modes.

\begin{theorem}
Let $B$ be a network and $\mathbf{1} = (1, 1, \ldots, 1) \in \mathbb{R}^{\card{B}}$.
Then the eager mixed semantics of $B$ modulo $\mathbf{1}$ is the synchronous update mode.
\end{theorem}
\begin{proof}
Let $x$ be a state of $B$,
and consider any transition that leaves $x$ for a state where at least one $j\in U(x)$ is \emph{not} updated.
This $j$ contributes a factor $1-\mathbf{1}_j$ to the probability of the transition: this is 0, therefore the transition may never happen.
Meanwhile, the transition that does update every $i \in U(x)$,
has probability $\prod_{U(x)} \mathbf{1}_i$, which is 1.
This leaves us with a Markov chain such that whenever we leave any $x$ the full $U(x)$ is updated with probability 1. This is exactly the synchronous dynamics.
\end{proof}

\begin{theorem}\label{thm:approx-async}
Let $B$ be a network, $p \in (0, 1]^{\card{B}}$, and let $\varepsilon > 0$.
Let $\Pr_{\varepsilon p}^{+}(x \to \cdot)$ and $\Pr_{p}^{(1)}(x \to \cdot)$
be the distributions of transitions leaving state $x$
respectively according to the eager mixed semantics modulo $\varepsilon p$ and
the fully asynchronous semantics modulo $p$.
Then, the former approximates the latter as $\varepsilon$ decreases.
Specifically, for every state $x$,
$\delta\left(\Pr_{\varepsilon p}^{+}(x \to \cdot), \Pr_{p}^{(1)}(x \to \cdot)\right) \to 0$ for $\varepsilon\to 0$, with leading order error linear in $\varepsilon$.
\end{theorem}
\begin{proof}
The two semantics already have the exact same probability distributions for steady states and states $x$ where $\card{U(x)} = 1$.
Then, let $x$ be a state such that $\card{U(x)} > 1$ and $x'$ such that  $\Pr_{\varepsilon p}^{+}(x\to x') > 0$.
If we denote by $U'\subseteq U(x)$ the indices of variables that change in $x'$,
then we have two cases to consider.
The first case is $\card{U'} > 1$: then of course $\Pr_{p}^{(1)}(x\to x') = 0$,
and the probability of $x\to x'$ in the weighted semantics is $\prod_{U'}\varepsilon p_i \prod_{U(x)\setminus U'} (1-\varepsilon p_i)/(1-\Pr(x\to x))$:
therefore, $\Pr_{\varepsilon p}^{+}(x\to x')$ has a leading term that is $O(\varepsilon^{n})$ for some $n\geq 1$.
The other case is $\card{U'}=1$, and then $x' = x^i$ for some unstable index $i$. Then:

{\footnotesize
\begin{align*}
\PR_{\varepsilon p}^{+}(x\to x') &= \frac{\varepsilon p_i \prod_{j\in U(x) \setminus \{i\}} (1-\varepsilon p_j)}{1-\prod_{j \in U(x)} (1-\varepsilon p_j) }\\
&= \frac{\varepsilon p_i (1- \varepsilon\sum_{j\in U(x) \setminus \{i\}} p_j + O(\varepsilon^2))}{1-(1 - \varepsilon \sum_{j\in U(x)} p_j + O(\varepsilon^2))}\\
&= \frac{\varepsilon p_i + O(\varepsilon^2)}{\varepsilon \sum_{j\in U(x)} p_j + O(\varepsilon^2)}\\
&= \frac{p_i (1 + O(\varepsilon))}{\sum_{j\in U(x)} p_j}
= \PR_{p}^{(1)}(x\to x') (1 + O(\varepsilon)),
\end{align*}}

which proves that the distance is $O(\varepsilon)$.
\end{proof}

\subsection*{Relation to other continuous-time semantics}
Lastly, let us consider continuous-time dynamics of Boolean networks as
given in Definition~\ref{def:ctmc-bn}.
This definition of $Q$ captures that the chain does not allow multiple variables to change simultaneously.
At the same time, for a network $B$ with rates $\lambda$ and a fixed time interval $h$,
we can consider a lazy mixed semantics where we
derive each variable's firing probability within~$h$ as
$p_i = 1 - \exp(-\lambda_i h)$. We prove that this is an approximation of the continuous dynamics, for small $h$.

\begin{theorem}\label{thm:approx-ctmc}
Let $B$ be a Boolean network, and let $Q$ be its rate matrix given $\lambda \in \mathbb{R}_{>0}^{\card{B}}$.
Let
$\Pr(x\to \cdot)(h)$ be the distribution of transitions leaving state $x$ according to the lazy mixed semantics of $B$ modulo $p(h) = (1 - \exp(-\lambda_1 h), \ldots, 1-\exp(-\lambda_{\card{B}} h))$ for $h>0$.
Then,
$\delta(\Pr(x\to \cdot)(h), \exp(hQ)) \to 0$ for $h\to 0$, with leading order error $O(h^2)$.
\end{theorem}
\begin{proof}

We expand $\exp(hQ)$ as $I + hQ + O(h^2)$.

On the main diagonal, $(I+hQ)$ has entries
$(I+hQ)(x,x)=1-h\sum_{x'\neq x} Q(x,x')=1-h\sum_{U(x)}\lambda_i$.
For our mixed semantics, instead:

{\footnotesize
\begin{align*}
\Pr(x\to x)(h) 
&= \prod_{U(x)} (1-p_i(h)) = \prod_{U(x)} (1-(1-\exp(-\lambda_i h))\\
&= \prod_{U(x)} \exp(-\lambda_i h) = \prod_{U(x)} (1 -\lambda_i h + O(h^2))\\
&= 1 -h\sum_{U(x)}\lambda_i  + O(h^2)
= \exp(hQ)(x,x) + O(h^2).
\end{align*}}

Off-diagonal, for each asynchronous target $x^i$, let $V = U(x)\setminus\{i\}$.
Then, we have $(I+hQ)(x,x^i)= h\lambda_i$, and:

{\footnotesize
\begin{align*}
\Pr(x\to x^i)
&=p_i\prod_{j \in V} (1-p_j)
 = (1-\exp(-h\lambda_i))\prod_{j \in V} \exp(-h\lambda_j)\\
&= (1-\exp(-h\lambda_i))\prod_{j \in V} (1 - h\lambda_j + O(h^2))\\
&= (h\lambda_i + O(h^2)) \left( 1 - h\sum_{j\in V} \lambda_j + O(h^2)\right)\\
&= h\lambda_i + O(h^2) = \exp(hQ)(x,x^i) + O(h^2).
\end{align*}}

Lastly, for  $d_H(x,x')>1$,
$(I+hQ)(x,x')=0$, and hence the distributional distance on these events is entirely due to $\Pr(x\to x')$,
which does allow multiple variables to change simultaneously.

Let $U'\subseteq U(x)$ be the indices of variables that change value from $x$ to $x'$.
Then:

{\footnotesize
\begin{align*}
\Pr(x\to x') &=\prod_{i \in U'}  p_i\prod_{j \in U(x)\setminus U'} (1-p_j)\\
&= \prod_{i \in U'}  (1-\exp(-h\lambda_i)) \prod_{j \in U(x)\setminus U'} \exp(-h\lambda_j)\\
&= \prod_{i \in U'}  (h\lambda_i)+O(h^2)) \prod_{j \in U(x)\setminus U'} (1 - h\lambda_j + O(h^2)).
\end{align*}}

Now, $\prod_{i \in U'}  (h\lambda_i)$ is $O(h^{\card{U'}})$, and $\card{U'}$ is exactly the Hamming distance $d_H(x,x')$,
which is at least 2 for this pair of states. Therefore, for every term in the product, there is a $k\geq 2$
such that the term is $O(h^k)$.
\end{proof}

Lastly, we show that over a fixed time interval $T$ split into discrete time steps of length $h$, the error vanishes linearly and no longer quadratically in $h$, while also growing linearly in $T$.

\begin{theorem}\label{thm:approx-ctmc-K}
Let $B,Q, \lambda, p, h$ be defined as in Theorem~\ref{thm:approx-ctmc}.
For a finite time interval $T=Kh$,
let $Pr^K(x_0, x)$ be the probability distribution of being in $x$ given $x_0$ after $K$ steps according to the lazy mixed semantics,
while $x_0\exp(TQ)$ is the corresponding distribution under the continuous-time dynamics.
Then, the total variation distance between $Pr^K(x_0, x)$ and $x_0\exp(TQ)$ is bounded by $O(hT)$.
\end{theorem}
\begin{proof}
We can rewrite the CTMC distribution at time $T$ as $\exp(TQ)=\exp(KhQ)=\exp(hQ)^K$.
This correctly describes the distribution of the CTMC at time $T$, because of the Markov property and time homogeneity.
Therefore, within every individual time increment $kh$, $k=1,\ldots,K$, 
the distance is $\delta(\Pr(x\to \cdot)(h), \exp(hQ))$ and is bounded above by $O(h^2)$
(Theorem~\ref{thm:approx-ctmc}).
In the worst case, these errors compound and lead to a total error $O(Kh^2)$; substituting $K=T/h$ gives $O(hT)$.
\end{proof}

\subsection*{Limitations}
The approximation result in Theorem~\ref{thm:approx-async} only holds in the limit:
at $\varepsilon=0$, the probability of every transition between states of $B$
modulo $\varepsilon p$ degenerates to zero, whereas the fully asynchronous semantics is independent of $\varepsilon$.
By contrast, at $h=0$ the lazy mixed semantics produces a distribution that only allows stuttering,
exactly like the continuous-time semantics: there can be no state change over a time interval of length $0$.

An immediate consequence of Theorem~\ref{thm:approx-ctmc-K} is that the error bound becomes vacuous as $T\to\infty$.
Intuitively, this indicates that the mixed semantics is only a good approximation on finite time horizons,
but cannot capture the asymptotic behaviour of the chain. A trivial example of this divergence would be a cyclic
attractor in the CTMC semantics that the mixed semantics might leave by changing multiple variables simultaneously.
For the same reason, similar infinite-time divergences may appear between the attractors in the fully asynchronous and eager mixed semantics. A possible exception is on networks where $\card{U(x)}\leq 1$ for every $x$ in an attractor: then introducing mixed transitions is structurally impossible for the mixed semantics, and behaviour is preserved at infinite-time. This condition is sufficient, but we do not claim it to be necessary.

\section{Simulation and Monitoring Algorithms}

\begin{algorithm}[t]
\caption{Stepping a simulation under lazy mixed semantics.}\label{alg:step-mixed}
\footnotesize

\textbf{input:}
A Boolean network $B=(X,f)$;
a state $x$ of $B$;
a vector of weights $p \in (0,1]^{\card{B}}$.

\textbf{output:} A successor of $x$ under lazy mixed semantics modulo $p$.

\begin{algorithmic}[1]
\State $x' \gets f(x)$
\State $U \gets \{ i \mid x_i \neq x'_i \}$
\State $\Pr \gets \text{empty map}$\label{step-mixed:cdf1}

\ForAll{$U' \subseteq U$}
\State $y \gets (x'_i\ \text{if}\ i\in U'\ \text{else}\ x_i,\ i=1,\ldots, \card{B})$
\State $\Pr(y) \gets \Pi_{U'} p_i \Pi_{U \setminus U'} (1-p_i)$
\EndFor

\State $K \gets$ keys of $\Pr$ sorted lexicographically
\State $\CDF \gets [\ (K[1], \Pr[K[1]])\ ]$\;

\ForAll{$i \in \{2, \ldots, \card{K}\}$}
    \State $c \gets \CDF[i-1] + \Pr[K[i]]$
    \State \Call{Append}{$\CDF$, $(K[i], c)$}
\EndFor\label{step-mixed:cdf2}

\State $u \gets$ random value $\sim \mathcal{U}(0,1)$\label{step-mixed:search1}
\State $j \gets$ \Call{Search}{$j>1$ s.t. $\CDF[j-1][2] \leq u < \CDF[j][2]$}
\If{$j=\bot$} $j\gets 1$ \EndIf
\State \Return $\CDF[j][1]$\label{step-mixed:search2}
\end{algorithmic}
\end{algorithm}

\begin{algorithm}[t]
\caption{On-the-fly version of Algorithm~\ref{alg:step-mixed}, with the same inputs and outputs.}\label{alg:step-mixed-fast}
\footnotesize

\begin{algorithmic}[1]
\State $y, x' \gets x, f(x)$
\State $U \gets \{ i \mid x_i \neq x'_i \}$
\State $u \gets$ random value $\sim \mathcal{U}(0,1)$
\State $\mathit{lo}, \mathit{hi} \gets 0, 1$

\ForAll{$i \in U$, in ascending order}
\State $q\gets$ \textbf{if} $x_i = 0$ \textbf{then} $(1-p_i)$ \textbf{else} $p_i$\label{step-mixed-fast:q}
\State $m \gets \mathit{lo} + q(\mathit{hi}-\mathit{lo})$\label{step-mixed-fast:m}
\If{$u < m$}\label{step-mixed-fast:left1}
\State $\mathit{hi}\gets m$
\If{$x_i$} $y_i \gets \neg x_i$\label{step-mixed-fast:left2}\EndIf
\Else\label{step-mixed-fast:right1}
\State $\mathit{lo}\gets m$
\If{$\neg x_i$} $y_i \gets \neg x_i$\label{step-mixed-fast:right2}\EndIf
\EndIf
\EndFor
\State \Return $y$
\end{algorithmic}
\end{algorithm}

\subsection*{Computing successors by Bernoulli samples}
Let us first recall an obvious way to simulate mixed semantics modulo $p$ by directly sampling the Bernoulli distribution of each unstable index.
When in state $x$, one first computes $U(x)$; then, for every $i \in U(x)$, one draws a
random value $u_i \sim \mathcal{U}[0,1)$ and tests it against $p_i$.
This gives a successor state $x'$ that has $x'_i = f(x_i)$ for every $i \in U(x)$ such that $u_i < p_i$, and
$x'_i = x_i$ for all other indices.
This method is conceptually simple and correct for lazy semantics, but requires $\card{U(x)}$ draws from a uniform PRNG and is ill-suited for eager dynamics.
In this case, the method becomes \emph{rejection sampling},
as we must reject the result whenever it is identical to $x$.
This outcome happens with probability $\Pr(x\to x) = \prod_{U(x)} (1- p_i)$,
and thus the expected number of PRNG draws becomes $\card{U(x)}/(1-\Pr(x\to x))$, which blows up for small weights.

\subsection*{Na\"ive CDF successor search}
A na\"ive alternative to rejection sampling is shown in Algorithm~\ref{alg:step-mixed},
which steps a simulation currently at state $x$ under lazy mixed semantics modulo~$p$.
It requires computing the transition probability distribution at $x$
and turning it into a (lexicographically ordered)
cumulative distribution function $\CDF$ (lines~\ref{step-mixed:cdf1}--\ref{step-mixed:cdf2}).
Then a random value $u$ is drawn uniformly from $[0,1)$ and used to perform a search in $\CDF$
that yields the next state (lines~\ref{step-mixed:search1}--\ref{step-mixed:search2}).
This algorithm manages to step the simulation with a single draw from a PRNG
in both the lazy and eager cases, but
requires time $O(2^{\card{U(x)}})$ to compile  $\CDF$, which makes it infeasible for networks with complex dynamics.

\subsection*{On-the-fly successor search}
Instead, we could exploit the fact that the states in $\CDF$ are always assumed to be in lexicographical order,
and the assumption that $U$ is automatically sorted when it is computed.
The result is the procedure shown in Algorithm~\ref{alg:step-mixed-fast}.
We first make a copy $y$ of the current state $x$ that will store the next state, 
then draw the random $u \in [0,1)$ and set two search bounds $\mathit{lo}, \mathit{hi}$ respectively to 0 and 1.
Then, we start descending the $\CDF$ tree without materializing it.
To do so, we consider the unstable variables of $x$ in ascending order.
For each such $x_i$, we determine its probability $q$ that $y_i$ will be 0:
this is $p_i$ if $x_i=1$, and $(1-p_i)$ otherwise (line~\ref{step-mixed-fast:q}).
At this point, we can split the search region by an intermediate value
$m=\mathit{lo} + q(\mathit{hi}-\mathit{lo})$, which is equivalent to making 
a decision on whether $y_i$ will be 0.
If $u$ falls to the left of $m$, then the new search region becomes $[\mathit{lo}, m]$,
and $y_i=0$.
This either means that $x_i=1$ and $f_i$ is being applied,
or vice versa $x_i=0$ and does not change (lines~\ref{step-mixed-fast:left1}--\ref{step-mixed-fast:left2}).
Dually, if $u \geq m$, the new region is $[m, \mathit{hi}]$ and
$y_i = 1$ (lines~\ref{step-mixed-fast:right1}--\ref{step-mixed-fast:right2}).
We then move to the next-greatest unstable index $i$.
Each iteration of the loop corresponds to one further step down the decision tree,
and the lowest indices are the most significant in the lexicographical ordering:
thus, processing them in ascending order ensures that we are making the most
significant tree descent decisions first.
Once all indices in $U(x)$ have been processed in this way, $y$ contains the new state.

\begin{algorithm}[t]
\caption{Eager version of Algorithm~\ref{alg:step-mixed-fast}, with the same inputs and outputs as Algorithm~\ref{alg:step-mixed}.}\label{alg:step-mixed-fast-eager}
\footnotesize

\begin{algorithmic}[1]
\State $y, x' \gets x, f(x)$
\State $U \gets \{ i \mid x_i \neq x'_i \}$
\State $u \gets$ random value $\sim \mathcal{U}(0,1)$
\State $\mathit{lo}, \mathit{hi}, \textit{change} \gets 0, 1, \textit{false}$
\State $\St \gets [\ 1\ ]$\label{alg:eager-st1}
\ForAll{$i \in U$, in descending order} \Call{Prepend}{$\St$, $(1 \mathord{-} p_i)\cdot\St[0]$}\label{alg:eager-st2}
\EndFor

\State $k\gets 0$
\ForAll{$i \in U$, in ascending order}
\If{$\neg\textit{change}$}
\State $r\gets$ $\frac{1-\St[k+1]}{1-\St[k]}(1-p_i)$\label{alg:eager-cond1}
\State $q\gets $ \textbf{if} $x_i = 0$ \textbf{then} $r$ \textbf{else} $1-r$
\Else $\ q\gets$ \textbf{if} $x_i = 0$ \textbf{then} $(1-p_i)$ \textbf{else} $p_i$\label{alg:eager-cond2}
\EndIf
\State $m \gets \mathit{lo} + q(\mathit{hi}-\mathit{lo})$
\State (Update $y, \mathit{lo}, \mathit{hi}$ as in Algorithm~\ref{alg:step-mixed-fast}, lines~\ref{step-mixed-fast:left1}--\ref{step-mixed-fast:right2})
\State $\mathit{change} \gets \mathit{change} \lor (y_i \neq x_i)$\label{alg:eager-change}
\State $k\gets k+1$
\EndFor
\State \Return $y$
\end{algorithmic}
\end{algorithm}

\begin{example}\label{ex:2bit-stuttering}
To illustrate our approach, we return to the Boolean network from Example~\ref{ex:2bit}
and show how both Algorithms~\ref{alg:step-mixed} and~\ref{alg:step-mixed-fast} would compute a single simulation step under lazy semantics (Fig.~\ref{fig:dtmc:stuttering}).

Fig.~\ref{fig:example2} visually shows how Algorithm~\ref{alg:step-mixed} walks down a decision tree
to evaluate a random $u\in [0,1)$ against the CDF list: each comparison against the CDF value $k_{ij}$ of some successor $ij$ halves the candidates, until a leaf is reached.
Assume, for instance, that we draw $u=0.65$ and $p_a=0.4, p_b=0.7$.
Then the CDF for the successor relation is
$k_{00} = 0.18, k_{01}=0.6, k_{10}=0.72$, and $k_{11}=1$.
Algorithm~\ref{alg:step-mixed} computes the full function explicitly and then
decides that the successor should be $10$, since $k_{01}\leq u < k_{10}$
(Fig.~\ref{example2:alg1}).
On the other hand, Algorithm~\ref{alg:step-mixed-fast}
starts by processing the smallest unstable variable $x_a$: thus, at this point $q = 0.6$ is the probability that $x'_a=0$ in the successor state.
The mid-point is $m=q$ because, at this point, the search region is still 
$[0,1]$. Since $u\geq m$, $x'_a$ is set to 1 and the search region becomes
$[0.6, 1]$.
The second iteration processes $b$. This time, $m=0.72 > u$: therefore, $x'_b$
is zero. The end result is the same successor state $10$ (Fig.~\ref{example2:alg2}).
\end{example}

\begin{figure}
\centering
\subfloat[Algorithm~\ref{alg:step-mixed} computes the full CDF and searches over it.\label{example2:alg1}]{
\centering
\begin{tikzpicture}[every node/.style={font=\footnotesize}]
\node (center) {};

\node[circle, draw, inner sep=2pt] (a0b0) {$00$};
\node[circle, draw, inner sep=2pt, right=1.1em of a0b0] (a0b1) {$01$};
\node[circle, draw, inner sep=2pt, right=1.1em of a0b1] (a1b0) {$10$};
\node[circle, draw, inner sep=2pt, right=1.1em of a1b0] (a1b1) {$11$};

\node[draw,yshift=3em, inner sep=1pt] (m1) at ($(a0b0)!0.5!(a0b1)$) {$u<k_{00}?$};
\node[draw,yshift=3em, inner sep=2pt] (m2) at ($(a1b0)!0.5!(a1b1)$) {$u<k_{10}?$};
\node[draw,yshift=3em, inner sep=2pt] (root) at ($(m1)!0.5!(m2)$) {$u<k_{01}?$};

\begin{scope}[->,>=latex]
\draw (root) edge node[left] {yes} (m1);
\draw (root) edge[very thick] node[right] {no} (m2);

\draw (m1) edge node[left] {yes} (a0b0);
\draw (m1) edge node[right] {no} (a0b1);

\draw (m2) edge[very thick] node[left] {yes} (a1b0);
\draw (m2) edge node[right] {no} (a1b1);

\end{scope}
\end{tikzpicture}}
\hspace{1em}
\subfloat[Algorithm~\ref{alg:step-mixed-fast} finds the same successor, without materializing the CDF.\label{example2:alg2}]{
\centering \footnotesize
\addtolength{\tabcolsep}{-3pt}
\raisebox{\depth}{%
\begin{tabular}{rrrrrr}
\toprule
$i$ & $q$ & $m$ & $u\mathord{<}m$ & $\mathit{lo}, \mathit{hi}$ & $x'$\\\midrule
$a$ & $0.6$ & $0.6$ & no & $[0.6, 1]$ & $10$\\
$b$ & $0.3$ & $0.72$ & yes & $[0.6, 0.72]$ & $\mathbf{10}$\\\bottomrule
\end{tabular}}}
\caption{Computing a successor of state $00$ for the network of Example~\ref{ex:2bit}
modulo $p_a=0.4$, $p_b=0.7$, after drawing $u=0.65$.}\label{fig:example2}
\end{figure}

\subsection*{On-the-fly eager successors}
Contrary to Bernoulli sampling, Algorithm~\ref{alg:step-mixed-fast} readily adapts to eager
semantics. The adapted procedure is shown in Algorithm~\ref{alg:step-mixed-fast-eager}.
To find an eager successor of $x$,
we first compute the probabilities $\St_x(i)$
that all unstable variables of $x$ \emph{except} the smallest $i$ do not change.
Thus, $\St_x(0) = \Pr(x\to x)$ is just the probability of stuttering,
and $\St_x(\card{U(x)}) = 1$ is the empty product (lines~\ref{alg:eager-st1}--\ref{alg:eager-st2}).
Then, throughout the main loop, we maintain a Boolean $\textit{change}$ that tracks whether at least
one unstable variable has changed value:
$\textit{change}$ is initially \emph{false},
and we flip it to \emph{true} as soon as one variable changes value in the successor (line~\ref{alg:eager-change}).
If $\textit{change} = \emph{false}$  after $k$ iterations of the loop,
then none of the smallest $k$ unstable variables have changed so far.
In this case, we condition the coefficient $q$ on the event that \emph{at least one} of the remaining $\card{U(x)}\mathord{-}k$
\emph{will} change.
This probability is exactly $1-\St_x(k)$.
Therefore, if $i$ is the unstable variable being processed,
then we compute $r = \frac{1-\St_x(k+1)}{1-\St_x(k)}(1-p_i)$,
i.e., the conditional probability that $x_i$ does not change,
and set $q$ to $r$ if $x_i=0$ and to $q=1-r$ otherwise (lines~\ref{alg:eager-cond1}--\ref{alg:eager-cond2}).
The rest of the loop proceeds as in Algorithm~\ref{alg:step-mixed-fast}.
As soon as $\textit{change}$ becomes \emph{true}, we stop conditioning.

By construction, this modified algorithm always steers away the search from the stuttering successor.
In the worst case, we begin the last iteration of the loop with 
$\textit{change} = \textit{false}$ and we have to choose between the
stuttering successor $x$ and a valid successor $x'$.
Then, we condition on the probability that the only remaining unstable variable
\emph{must} change. This collapses the probability of picking $x$ to zero.

\begin{example}
We consider once again the network from Example~\ref{ex:2bit} with the same weights
$p_a=0.4, p_b=0.7$ as in Example~\ref{ex:2bit-stuttering}, but this time we want to find
an eager successor of $00$.
Since both variables are unstable, the vector $\St_{00}$ has $\St_{00}(0)=(1-p_a)(1-p_b)=0.18, \St_{00}(1)=1-p_b=0.3,\St_{00}(2)=1$.
We omit the $00$ subscript for the sake of conciseness.

Assume we draw $u=0.5$.
In the first iteration of the loop we consider $x_a$. As its value is $0$, we have 
$m = lo + \frac{1-\St(1)}{1-\St(0)}(1-p_a)(hi - lo) = \frac{21}{41} \approx 0.512$.
Since this value is larger than $u$, $x_a$ is not affected by the transition;
hence, the search region shrinks to $\left[0,\frac{21}{41}\right)$, and we move to the next iteration of the loop where we consider $x_b$.
Now, 
$m = lo + \frac{1-\St(2)}{1-\St(1)}(1-p_b)(hi-lo) = lo = 0$ because $\St(2)=1$ and, again, $x_b=0$. Since $u>m$, the algorithm selects $01$ as the successor.
As explained above, at this point of the algorithm the result $m=lo$ is by design: variable $x_b$ \emph{must} change to have an eager successor.
\end{example}

\begin{algorithm}[t]
\caption{Fast unstable sets.}\label{alg:fast-u}
\footnotesize
\textbf{input:}
A Boolean network $B=(X,f)$;
a state $x$ of $B$;
the interaction graph $(X,E)$ of $B$

\textbf{output:} The unstable set $U(x)$

\textbf{globals:} Cache $c$ mapping a state $s$ to a previously computed pair
$(f(s), U(s))$; variables $y$, $y'$.

\begin{algorithmic}[1]
\If{$c(x) = (t, U)$}
\State $y, y' \gets x, t$
\State \Return $U$
\ElsIf{$y = \bot$} $x' \gets f(x)$\label{fast-u:full}
\Else
\State $x', D\gets y', \{i \mid x_i\neq y_i\}$\label{fast-u:V1}
\ForAll{$j$ s.t. $\exists i \in D. (i, j) \in E$} $x'_j \gets f_j(x)$ \EndFor\label{fast-u:V2}
\EndIf
\State $y, y' \gets x, x'$
\State $U \gets \{i \mid x_i \neq x'_i\}$
\State $c(x) \gets (x', U)$
\State \Return $U$

\end{algorithmic}
\end{algorithm}

\subsection*{Fast unstable sets}
A simple way to speed up this algorithm is to cache the unstable set $U(x)$
of visited states; however, this has limited effect in networks where we
often discover new states.
We present a more effective approach that exploits the network's interaction graph (Algorithm~\ref{alg:fast-u}).
Specifically, 
we build a cache $c$ that stores, for a state $x$, its unstable set and its synchronous target;
furhtermore, we always preserve the most recent state $y$ for which we
computed $U(y)$, along with $y'=f(y)$, in dedicated global variables.
Now, every time we have to compute $U(x)$ for $x\neq y$, and $y$ is not undefined,
we consider the variables $D= \{i \mid x_i\neq y_i\}$ on which $x$ differs from $y$.
Then, we make a copy $x'$ of $y'$ and only recompute
$x'_j = f_j(x)$ iff there is some $i \in D$ such that
$i\to j$ in the interaction graph of $B$ (lines~\ref{fast-u:V1}--\ref{fast-u:V2}).
The intuition here is that all other variables in $x'$ are only influenced by variables
that have the same value in $x$ and $y$, and therefore their own values must be the same as in $y'$.
Thus, $x'$ as computed this way is exactly $f(x)$ and can be used to derive $U(x)$.

Under this procedure,
computing the entire $f(x)$ from scratch becomes a rare occurrence:
unless the interaction graph is very dense, it happens only at warmup time, when $y,y'$ have not been assigned yet (line~\ref{fast-u:full}).
For sparse interaction graphs, the average computation cost is significantly cheaper.

\begin{table}[t]
\centering 
\caption{Summary of Boolean relations required by Algorithm~\ref{alg:monitor}.}\label{tab:bdds}
\addtolength{\tabcolsep}{-4pt}
\begin{tabular}{lll}\toprule
$T(x, x')$ & $x'$ is a successor of $x$ & Computed from $f$  \\
$T^+(x, x')$ & \makecell[cl]{$x'$ reachable from $x$\\in $k\mathord{>}0$ steps} & Transitive closure of  $T$ \\
$T_S^+(x, x')$ & $T^+$ without leaving $S$ & Transitive closure of $T \land S$ \\
$\mathit{SCC}(x,x')$ & \makecell[cl]{$x, x'$ belong to the\\ same SCC} & $(x=x') \lor (T^+(x, x') \land T^+(x', x))$\\
$\mathit{Cycle}(S)$ & $S$ contains $k>0$ cycles & $\exists x\in S. T_S^+(x,x)$\\
\bottomrule
\end{tabular}
\end{table}

\begin{algorithm}[pt]
\caption{Monitoring $\Inf(B_m)$ in a Boolean network.}\label{alg:monitor}
\small
\textbf{input:}
A Boolean network $B=(X,f)$;
a state $x$ of $B$;
a subspace pattern $m$ of $B$;
the interaction graph $(X, E)$
and its transitive closure $(X, E^+)$;
relations from Table~\ref{tab:bdds}

\textbf{output:} 
A verdict: \texttt{Good} (every extension of the simulation will visit $B_m$ infinitely often),
\texttt{Bad} (no extension of the simulation will visit $B_m$ infinitely often),
\texttt{Ugly} (no further monitoring may give a better verdict),
or $\bot$ when a verdict cannot be reached in this state.

\begin{algorithmic}[1]
\If{$x \not\in B_m$}
\State $T \gets \{i \mid i \in \mathrm{dom}(m) \land x_i \neq m_i \}$
\If{$\exists j \in T. j \not\in U(x) \land \forall i \in U(x).  (i, j) \not\in E^+$} 
\State \Return \texttt{Bad} \EndIf\label{monitor:bad-easy}
\Else
\If{$\mathrm{dom}(m) \cap U(x) = \emptyset \land \forall i \in U(x). \forall j \in \mathrm{dom}(m) . (i, j) \not\in E^+$}
\State \Return \texttt{Good} \EndIf\label{monitor:good-easy}
\EndIf
\State $R \gets x \lor T^+(x)$\label{monitor:hard1}
\State $\mathit{nice}, \mathit{rough}, \mathit{ugly} \gets \mathit{false}, \mathit{false}, \mathit{true}$
\While{$R \neq \emptyset$}
\State $y \gets $ any state in $R$
\State $K \gets SCC(y)$
\State $\mathit{nice}_K \gets \mathit{Cycle}(K) \land ((K \land B_m) \neq \emptyset)$
\State $\mathit{rough}_K \gets \mathit{Cycle}(K \land \neg B_m)$
\State $\mathit{bssc}_K \gets K = T^+(y)$

\State $\mathit{ugly}_K \gets \mathit{nice}_K \land \mathit{rough}_K\land \mathit{bssc}_K$
\If{$\mathit{ugly}_K \land x \in K$} \Return \texttt{Ugly} \EndIf
\State $R \gets R \land \neg K$
\State $\mathit{nice} \gets \mathit{nice} \lor \mathit{nice}_K$
\State $\mathit{rough} \gets \mathit{rough} \lor \mathit{rough}_K$
\If{$\mathit{bssc}_K$} $\mathit{ugly} \gets \mathit{ugly} \land \mathit{ugly}_K$ \EndIf
\EndWhile\label{monitor:hard2}
\If{$\mathit{ugly}$} \Return \texttt{Ugly}\EndIf
\If{$\mathit{nice}\land\neg rough$} \Return \texttt{Good}\EndIf
\If{$\mathit{rough}\land\neg\mathit{nice}$} \Return \texttt{Bad}\EndIf
\State \Return $\bot$

\end{algorithmic}
\end{algorithm}

\subsection*{Monitoring network dynamics}
In general, a \emph{monitoring} procedure analyzes a finite simulation trace $t$ from a system
and attempts to infer properties of every infinite evolution that has $t$ as its prefix.
In the context of Boolean networks, we want to assess whether all trajectories starting with $t$
will visit a known subspace $B_m$ infinitely often: we denote this condition by $\Inf(B_m)$.
By the Markov property, this only requires processing the \emph{last} state in $t$.
Therefore, our procedure (Algorithm~\ref{alg:monitor}) takes as input a single state
$x$ and the pattern $m$ of the target subspace, and may optionally return one of three verdicts.
A \texttt{Good} verdict indicates that \emph{every} extension of the simulation starting
from this state will satisfy $\Inf(B_m)$.
A \texttt{Bad} verdict is the opposite: it states that no extension of the simulation starting
from this state will satisfy $\Inf(B_m)$.
Lastly, an \texttt{Ugly} verdict means that some extensions of the simulation may satisfy
$\Inf(B_m)$, others will not, and no further monitoring will be able to provide either a 
\texttt{Good} or \texttt{Bad} verdict~\cite{DBLP:journals/tosem/BauerLS11}.
The empty verdict $\bot$ means that the analysis is inconclusive
but further monitoring might reach a final conclusion.

The procedure adapts a similar technique for symbolic automata~\cite{DBLP:conf/rv/Stefano25}.
However, the explicit state space analysis of the original procedure would not scale in the context of Boolean networks:
therefore, we replace it with symbolic reasoning based on the interaction graph of the network and its
transition relation.

First, we can make simple inferences based on the transitive closure of the interaction graph.
If we are \emph{not} in $B_m$, then there is at least one variable $j$ such that $x_j \neq m_j$.
To reach $m$, the value $x_j$ needs to flip. 
If this variable is stable, then a value change must be caused either by $j's$ predecessors in the
interaction graph, or indirectly by their predecessors, and so on.
In other words, if we build the \emph{closure} of the network's interaction graph $(X,E)$, we
obtain a graph $(X,E^+)$ such that $(i,j) \in E^+$ whenever $x_i$ may directly or indirectly cause
a change of $x_j$ in the future.
But now, if there is no unstable index $i$ in $x$ such that $(i,j) \in E^+$, then there is no evolution of
the network past state $x$ that can flip $x_j$. This is sufficient to prove that $B_m$ may not be
reached in the future (line~\ref{monitor:bad-easy}).
Conversely, if we are in state $x \in B_m$,
all variables in $\mathrm{dom}(m)$ are stable in $x$, and no unstable variable may influence them, it is impossible for the network to leave the subspace, which proves $\Inf(B_m)$ (line~\ref{monitor:good-easy}).
Note that these checks are stronger than simply refuting or proving 
$\Inf(B_m)$. If neither is satisfied, then either $x$ is not part of the subspace
but the network can reach it, or $x$ is part of the subspace but the network can leave it.

In the general case, we need to reason on the \emph{strongly connected components} (SCCs)
that may be reached from $x$.
To that end, we to introduce a few Boolean relations that we sull use to recreate the approach
of ~\cite{DBLP:conf/rv/Stefano25} without materializing the network's state space.
All of them are represented as Boolean formulas over
$\card{B}$ unprimed and $\card{B}$ primed variables that represent a pair of states $x,x'$.

Let $T(x,x')$ be the transition relation of $B$, with is directly derived from $f$
and is augmented with additional constraints that encode the
assumed semantics (mixed or fully asynchronous, lazy or eager).
Then, let $T^+(x,x')$ be the (forward) \emph{reachability} relation between any two states of $B$,
that is, the transitive closure of $T$. Intuitively,
$T^+(x,x') = 1$ iff the network may evolve from $x$ to $x'$ by a sequence of one or more transitions.
Two states are in the same SCC if they are the same state, or if $T^+(x,x') \land T^+(x', x)$: we denote this relation by $\mathit{SCC}(x, x')$.
We also define, given a set of states $S$ and assuming $x \in S$, a variation of forward reachability restricted to $S$, which we denote by $T_S^+(x,x')$.
Table~\ref{tab:bdds} provides a summary of these relations and how they can be computed.

For each of those relations $Z$, we denote by $Z(x)$ the set $\{x' \mid Z(x, x')\}$.
This is simply the formula obtained by replacing each unprimed variable by its value in $x$, while leaving the primed variables free.
Thus, for instance, the set of successors of $x$ is denoted $T(x)$.

\begin{table}[t]
    \centering
    \setlength{\tabcolsep}{3pt}
    \caption{Benchmark for our experimental evaluation.}\label{tab:benchmarks}
    \footnotesize
    \begin{tabular}{lrrrrrr}\toprule
\multirow{2}{*}{\textbf{Name}}    &   \multirow{2}{*}{\textbf{$\card{X}$}}  &  \multirow{2}{*}{\textbf{$\card{I}$}}   & \multicolumn{2}{c}{$\deg(x_i)$} & \multicolumn{2}{c}{$BC(x_i)$}\\
& & & \makecell{avg} & \makecell{max} & \makecell{avg} & \makecell{max}\\
\midrule
\texttt{breast-cancer-bt549}~\cite{taoma_boolean_2024}
&   117  & 8 & 4.47 & 24 &  0.02 & 0.31
\\
\texttt{breast-cancer-mdamb231}~\cite{taoma_boolean_2024}
& 117 & 7 & 4.58 & 20 & 0.02 & 0.25
\\
\texttt{budding-yeast-cell-cycle}~\cite{DBLP:journals/bmcbi/FaureCCT07}
&   18  &     0    &  6.11   &     15    &     0.06   &    0.33
\\
\texttt{epithelial}~\cite{tsirvouli_middle-out_2020}
& 183 & 0 & 6.58 & 27 & 0.01 & 0.12
\\
\texttt{mammalian-cell-cycle}~\cite{DBLP:conf/ismb/FaureNCT06}
&   10  &     1    &  6.60   &     11    &     0.07   &    0.19
\\
\texttt{immune-system}~\cite{DBLP:journals/bmcsb/HelikarKMBRMWSLR12}
&   164  &     13    & 5.88   & 32   &     0.01   & 0.17
\\
\texttt{merge-hematopoiesis}~\cite{DBLP:journals/bmcbi/LiAGQ25}
&   18  &     0    &  8.00   &     18    &     0.06   &    0.36
\\
\texttt{pancreatic-cancer-reduced}~\cite{plaugher_modeling_2021}
&   22   &    5     &    4.59    &  9  &     0.07   &  0.27
\\
\texttt{tournier-apoptosis}~\cite{tournier_uncovering_2009}
&   12   &    1     &    4.42    &  7  &     0.07     &  0.22
\\
\bottomrule
\end{tabular}
\end{table}

\begin{table}[t!]
\caption{Tools used in our experimental evaluation.}\label{tab:tools}
\setlength{\tabcolsep}{2pt}
\centering
\footnotesize
\begin{tabular}{llllcc}\toprule
\textbf{Name}  & \textbf{Abbrv.} & \textbf{Language} & \makecell{\textbf{Backend}\\ \textbf{software}} & \makecell{\bfseries Mixed}
& \makecell{\bfseries Weighted}
\\\midrule
\multicolumn{6}{c}{\emph{Eager semantics}}\\\midrule
AEON.py~\cite{DBLP:journals/bioinformatics/BenesBHPSS22} & \textsf{Ae}
& Python & AEON~\cite{DBLP:conf/cav/BenesBKPS20} & \\
BioLQM~\cite{naldi_biolqm_2018} & \textsf{Bl}
& Java & --- \\
PyBoolNet~\cite{klarner_pyboolnet_2017} & \makecell[cl]{\textsf{Pb}, \textsf{Pbm}}
& Python & BNetToPrime & $\bullet$
\\
\midrule
\multicolumn{6}{c}{\emph{Lazy semantics}}\\\midrule
ASSA-PBN~\cite{DBLP:conf/cmsb/MizeraP0Y18} & \textsf{As} & Java & --- & $\bullet$ & $\bullet$
\\
\MABOSS~\cite{DBLP:journals/bmcsb/StollVBC12} & \textsf{Mb} & C++ & --- & & $\bullet$
\\
\midrule
\textsc{Hoax} (ours) & \makecell[cl]{\textsf{Hx}, \textsf{Hxm}, \textsf{Hxl}}
& Python & 
\makecell[cl]{
OxiDD~\cite{DBLP:conf/tacas/HusungDHK24}
}
& $\bullet$ & $\bullet$
\\
\bottomrule
\end{tabular}
\end{table}

We are now ready to present our algorithm in the general case (lines~\ref{monitor:hard1}--\ref{monitor:hard2}).
We can use  binary decision diagrams (BDDs)~\cite{DBLP:journals/tc/Akers78}
to represent the relations and sets we need.
Most of them (namely $T$, $T^+$,
$\mathit{SCC}$) need only be computed and minimized once, before monitoring starts.

We initialize a BDD $R$ to represent the set that includes $x$ as well as all states reachable from it.
Then, we progressively extract and process its strongly connected components.
Namely, we pick an arbitrary state $y \in R$ and compute $K=\mathit{SCC}(y)$.
We can perform two checks on $K$: first, if it contains at least one cycle and it intersects $B_m$, then the network allows for an extension that visits it infinitely often. In this case, we say that $K$ is a \emph{nice} component for  $\Inf(B_m)$.
The other check is whether it also contains at least one cycle that never intersects 
$B_m$: this allows the network to cycle forever out of $B_m$, so we say that $K$ is a \emph{rough} component for  $\Inf(B_m)$.
Lastly, $K$ is \emph{ugly} for $\Inf(B_m)$ if it is both nice and rough, and additionally it is a \emph{bottom SCC}. This is true if and only if the set of states reachable from $y$ is exactly $K$, i.e., a trajectory that reaches $K$ can never leave.
If $K$ is ugly, and additionally $x \in K$, then we can immediately reach an \texttt{Ugly} verdict.
Otherwise, we remove the entire component from $R$,
and update three Booleans \emph{nice}, \emph{rough}, and \emph{ugly}.
The first two record respectively whether the algorithm encountered at least one nice or rough SCC; the last tracks whether \emph{all} bottom SCCs analyzed were also ugly.
Then, we move on to analyze another reachable SCC.

We leave the loop when $R=\emptyset$, i.e., we have no SCCs left to process. 
At this point, if the \emph{ugly} flag is \emph{true}, we return \texttt{Ugly}:
a trajectory after $x$ may always be extended to satisfy or violate $\Inf(B_m)$, and hence there is no point in further monitoring.
If the \emph{ugly} flag is \emph{false}, then we can derive a verdict in two other cases.
If $\mathit{nice}\land\neg\mathit{rough}$, there exists some reachable cyclic behaviour that visits $B_m$, and there is no reachable cycle that avoids $B_m$ forever. Therefore, the verdict is \texttt{Good}.
Vice versa, on $\mathit{rough}\land\neg \mathit{nice}$ the verdict is \texttt{Bad}.
In all other cases, we cannot derive a verdict and must keep monitoring.

Another possible optimization, not shown here, is based on \emph{cone of influence} analysis, also known as \emph{slicing}~\cite{DBLP:conf/compos/BerezinCC97}.
Given the fixed variables of our target subspace, we can determine which variables may directly or indirectly affect them, again by looking at the closure of the interaction graph.
Then, we can build BDDs that only consider these ``relevant'' variables while ignoring the others.

\paragraph*{Monitoring of compound conditions}

Given a condition $\varphi$, we may also monitor for its negation $\neg \varphi$. To do so, one simply monitors for $\varphi$ and flips \texttt{Good} and \texttt{Bad} verdicts, while leaving all others unchanged. We denote a condition $\neg\Inf(B_m)$ by $\Fin(B_m)$.
Arbitrary Boolean combinations of $\Inf$ and $\Fin$ conditions are known as
Emerson--Lei conditions~\cite{DBLP:journals/scp/EmersonL87}.
We can handle one such condition by transforming it into
disjunctive normal form (DNF), where each term is a conjunction $\bigwedge_i \Inf(A_i) \land \bigwedge_j \Fin(B_j)$.
Then, a path that satisfies the DNF exists iff, for at least one term,
the states reachable from $x$ and restricted to $\neg\bigcup_j B_j$ contain one cycle that intersects every $A_i$.
To check whether a path that refutes the DNF also exists, we compute its dual
(swapping $\Inf$/$\Fin$ and $\land$/$\lor$), turn it into DNF, and then check whether we can satisfy it.
Then, satisfying paths without refuting paths imply \texttt{Good};
the converse implies \texttt{Bad};
and having both within every reachable bottom SCC implies \texttt{Ugly}.
All other cases lead to an indeterminate verdict.
The DNF conversion may have an exponential size blowup. This is unavoidable, since checking Emerson--Lei conditions is NP-complete~\cite{DBLP:journals/scp/EmersonL87}.

\paragraph*{On \texttt{Ugly} verdicts}
Our monitoring procedure considers all paths regardless of their probability.
However, in a Markov chain, a trajectory that enters a finite bottom SCC $K$ visits every state of $K$ infinitely often with probability 1: thus, if $K$ intersects $B_m$, $\Inf(B_m)$ holds almost surely.
An \texttt{Ugly} verdict implies that every trajectory will enter one such component with probability 1: therefore, under this almost-sure interpretation, we may treat \texttt{Ugly} verdicts as \texttt{Good} for $\Inf(B_m)$, and \texttt{Bad} for $\Fin(B_m)$.

\section{Experimental Evaluation}

\begin{figure*}[pt]
    \centering
    \subfloat[Small networks $(\card{B} \leq 22)$.]{\includegraphics[width=0.5\textwidth]{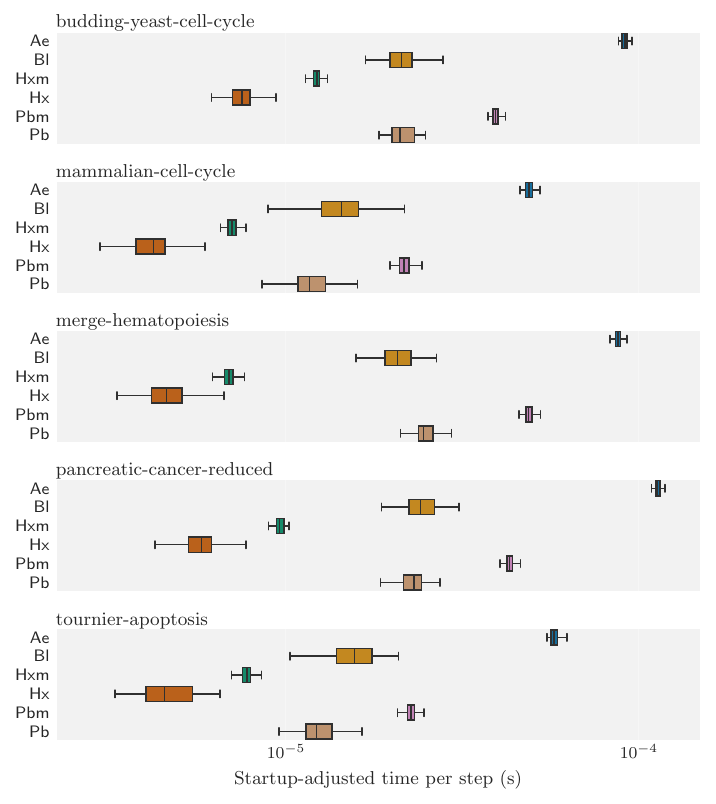}}
    \subfloat[Large networks $(\card{B} \geq 117)$.]{\includegraphics[width=0.5\textwidth]{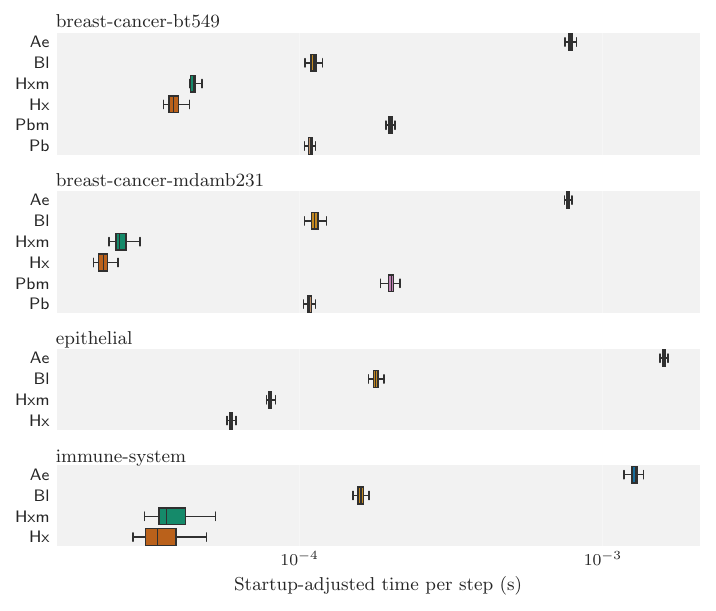}}
    \caption{Startup-adjusted time per simulation step with eager semantics.}\label{fig:eager-box}
\end{figure*}

\subsection*{Benchmark selection}
We consider a selection of Boolean networks from the literature,
summarized in Table~\ref{tab:benchmarks}.
For each network, we report how many variables it contains ($\card{X}$) and how many of these are \emph{inputs} ($\card{{I}}$).
An input is a variable without a defined update function in its machine-readable description. We assume that the value of these variables is determined in the initial simulation state and remains unchanged throughout the simulated trajectory.
For each network, we also give some metrics about its interaction graph:
namely, the average and maximum out-degree $(\deg(x_i))$ and normalized betweenness centrality~\cite{freeman_set_1977} $(BC(x_i))$ of the graph's nodes.
Intuitively, these capture the direct and indirect influence that each variable has on the rest of the network; higher values indicate networks with denser interaction graphs and hence more intricate interplay between variables~\cite{DBLP:journals/bioinformatics/WeidnerSWILK21}.

\subsection*{Implementation and baseline tools}
We build a prototype implementation of our procedure as part of \textsc{Hoax}, a customizable utility for simulation and monitoring of symbolic automata~\cite{DBLP:conf/rv/Stefano25}. The tool is written in Python; its main external dependency is OxiDD~\cite{DBLP:conf/tacas/HusungDHK24}, a Rust library for BDD manipulation, which we only use for monitoring.
We consider two eager configurations, one using mixed updates (\textsf{Hxm}) and another implementing fully asynchronous updates (\textsf{Hx}). The latter uses a simple, explicit CDF construction, similar to Algorithm~\ref{alg:step-mixed} but limited to $O(\card{U(x)})$ successors and thus efficient in practice, while also implementing fast unstable sets (Algorithm~\ref{alg:fast-u}).
We compare these configurations with a collection of existing tools for Boolean network analysis, summarized in the \emph{Eager semantics} section of Table~\ref{tab:tools}.
For each tool, the table reports an abbreviation for each configuration that we considered,
the language in which the tool is implemented, the backend analysis software it relies upon (if any), and whether it supports mixed and/or weighted updates.

For lazy trajectories, we compare 
a lazy mixed configuration of \HOAX (\textsf{Hxl}) with ASSA-PBN, a tool that supports probabilistic Boolean networks (PBNs)~\cite{DBLP:journals/bioinformatics/ShmulevichDKZ02}. In fact, we can always encode a lazy mixed semantics modulo $p$ into a (synchronous) PBN that updates each $x_i$ either by its update function $f_i$ with probability $p_i$, or by the projection function $\pi_i(x)=x_i$ with probability $1-p_i$.
We also compare with \MABOSS, which simulates CTMC dynamics with a kinetic Monte Carlo method~\cite{DBLP:journals/bmcsb/StollVBC12}.
These tools are reported in the \emph{Lazy semantics} section of Table~\ref{tab:tools}.

All experiments are run on a GNU/Linux workstation equipped with an Intel Core i7-5820K CPU and 32 GiB of physical memory.

\subsection*{Evaluation on eager trajectories}
We compare the fully-asynchronous and mixed eager configurations of \HOAX with the \emph{eager} tools from Table~\ref{tab:tools}.
For the mixed configuration of \HOAX we assume that every weight is equal to $0.5$; the mixed configuration of PyBoolNet (\textsf{Pbm}) may not be weighted explicitly, and the project does not document which probability distribution it assigns to candidate successor states.

We compute random trajectories of each network from our benchmark using each tool, until we obtain $100$ trajectories of $10^4$ steps each. We track the time needed to obtain each trajectory: we also perform a separate simulation run of length $1$ to estimate the tool's startup time for that network. We then subtract the time of this dummy simulation from the trajectory time. This lets us compute the \emph{startup-adjusted} per-step simulation time by dividing the result by the trajectory length.

The box plots in Fig.~\ref{fig:eager-box} summarize the results. The fully asynchronous \HOAX configuration (\textsf{Hx}) is always the fastest and is always followed by the mixed configuration (\textsf{Hxm}).
Under full asynchrony, per-step times are consistently lower than $10^{-4}$ seconds on all networks and go below $10^{-5}$ seconds on every small network; on all large networks and on several small ones, the performance gap with other tools approaches or surpasses one order of magnitude.
The mixed configuration consistently requires less than $10^{-4}~\mathrm{s}$ per step, even on large networks. Its times also show a much smaller variance than those for the fully asynchronous one, which is unsurprising: Algorithm~\ref{alg:step-mixed-fast-eager}, used by \textsf{Hxm}, always processes all unstable indices, while the explicit CDF search used by \textsf{Hx} may terminate early depending on the value of $u$.
\textsf{Bl} and \textsf{Pb} follow, with largely comparable runtimes; \textsf{Pbm} steps incur a median 86\% slowdown compared to \textsf{Pb}. In contrast, the median slowdown of \textsf{Hxm} compared to \textsf{Hx} is roughly 50\%.
Additionally, the PyBoolNet configurations are missing from the box plots for \texttt{epithelial} and \texttt{immune-system} because it failed to find the prime implicants for those networks within a time limit of $60~s$. Note that prime implicant extraction may require exponential time~\cite{DBLP:journals/dm/ChandraM78}.
Lastly, AEON.py's lower performance is likely due to being strongly oriented to symbolic analysis: by this design, it incurs an $O(\card{B})$ price every time it has to compute the unstable set of the current state.

\begin{figure}[tb]
    \centering
    \includegraphics[width=0.9\linewidth]{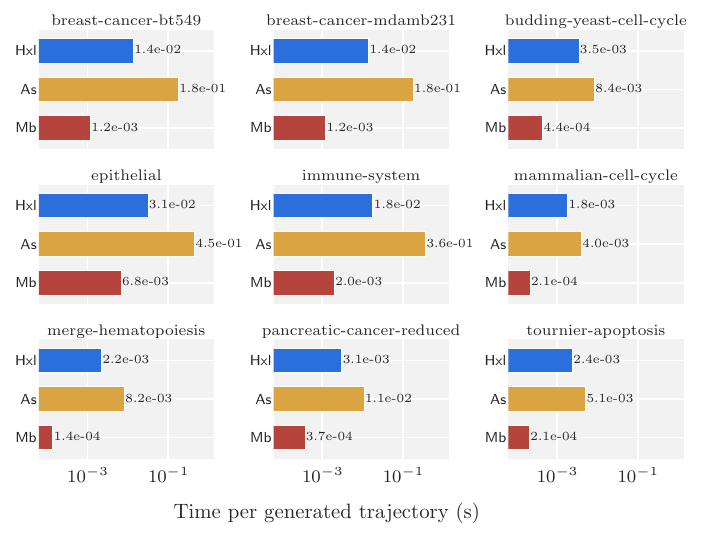}
    \caption{Average startup-adjusted per-trajectory time with lazy semantics.}\label{fig:lazy-bar}
\end{figure}

\begin{figure}[t!]
    \centering
    \includegraphics[width=\linewidth]{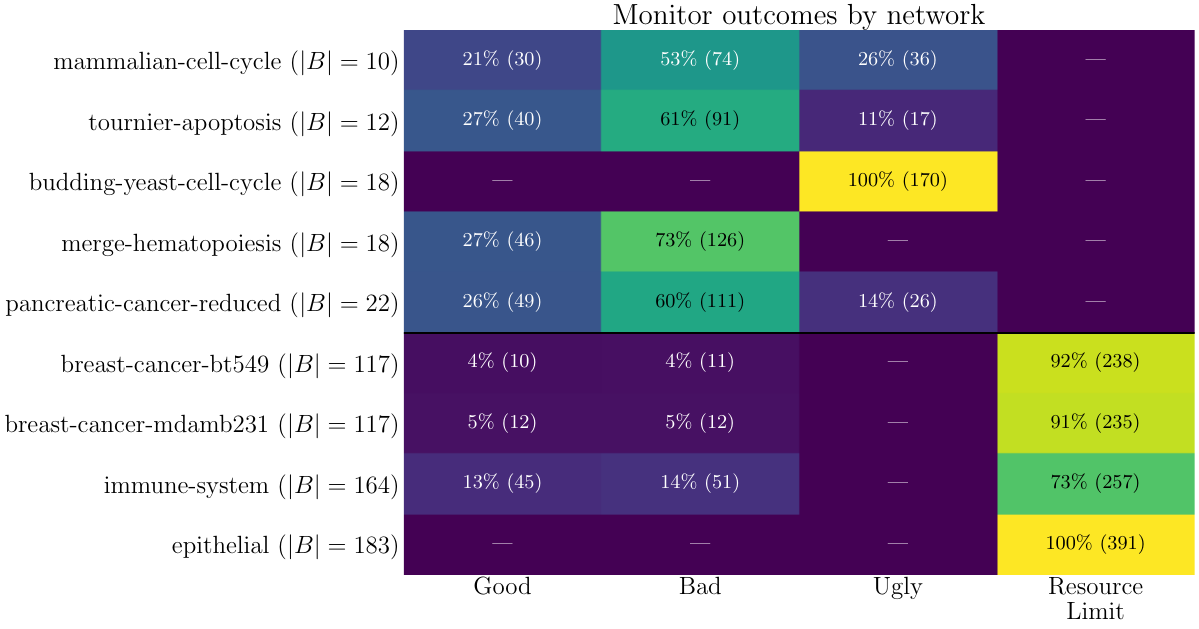}
    \caption{Monitoring verdicts for each network, in percentage and absolute numbers.}\label{fig:monitor}
\end{figure}

\begin{figure}[t!]
    \centering
    {\includegraphics[width=\linewidth]{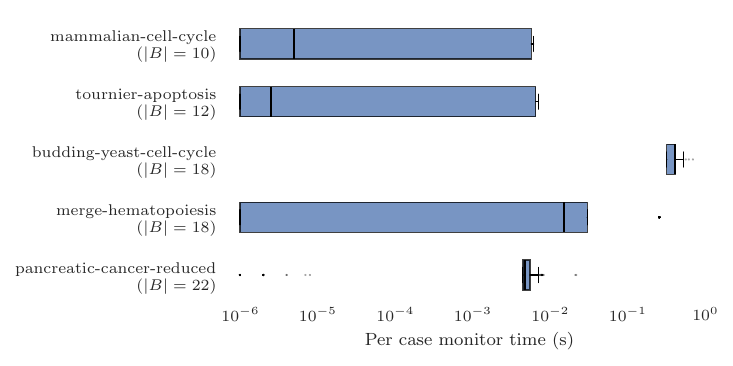}}
    
    \caption{Per-case monitoring times (small networks).}\label{fig:mon-time-small}
\end{figure}

\begin{figure}[t!]
    \centering
    {\includegraphics[width=\linewidth]{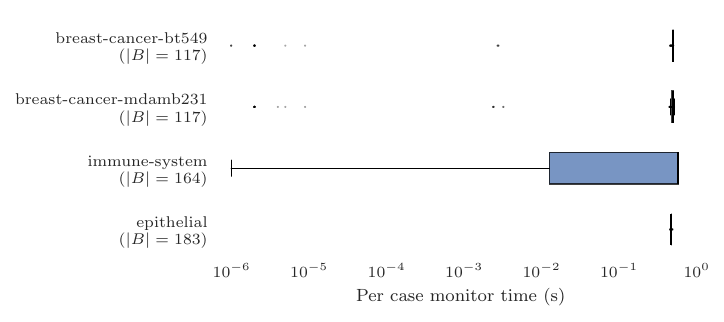}}
    
    \caption{Per-case monitoring times (large networks).}\label{fig:mon-time-large}
\end{figure}

\subsection*{Evaluation on lazy trajectories}
When comparing \HOAX and ASSA-PBN against \MABOSS, we need to address a fundamental difference in the way simulations are generated by these tools.
\MABOSS implements the Gillespie algorithm, which is based on uneven time intervals: thus, each step in a \MABOSS trajectory is obtained by sampling the time needed to observe a state change, and then determining which variable has changed in that interval.
In turn, the lazy-trajectory approximation of these dynamics assumes a fixed time step, during which nothing might change.
Therefore, in our performance comparison we consider (startup-adjusted) average \emph{per-trajectory} times.

We ask \MABOSS to produce a trajectory of $60$ time units for each network, with a fixed rate $\lambda=1$ associated to each variable;
then, we use ASSA-PBN and \HOAX in its lazy configuration (\textsf{Hxl}) to produce simulations with the same rates and overall length, where each step covers $h=10^{-1}$ time units.
Thus, these trajectories always contain $600$ steps each.

We repeat this process $200$ times per tool and instrument the experimental loop to discard startup time from the overall measurements. Finally, we take the total elapsed time and divide it by $200$ to obtain the average per-trajectory times shown in Fig.~\ref{fig:lazy-bar}.
\MABOSS outperforms the other tools on every network, likely due to its event-based algorithm and its efficient C++ implementation; however, its margin is strongly network-dependent and is smallest on the largest network, \texttt{epithelial}. 
\textsf{Hxl} is consistently second and its runtime has the smallest relative growth with network size.
Its advantage over ASSA-PBN grows sharply on larger networks:
we believe this is mainly due to the former being tailored to this specific type of network dynamics, unlike the latter which supports a larger family of probabilistic Boolean networks.

\subsection*{Monitoring small networks}
We start our evaluation of monitoring from small networks: for these, computing attractors with AEON.py is feasible and provides a ground truth.
For each small network $B$, we pick the two largest cyclic attractors and sample a representative, non-steady start states $x$, $x'$ from each of them. 
If the network has fewer than two such attractors, we sample the remaining start states at random, only rejecting steady states.
We then consider all the $2\card{B}$ subspaces of codimension 1, as well as randomly sampled, distinct subspaces of codimension 2 (up to 20), 3 (up to 20), and 5 (up to 10).
For each of these subspaces $B_m$ we can immediately compute the ground truth of $\Inf(B_m)$.
If the start state lies in a cyclic attractor $A$, the verdict is \texttt{Bad} if $A \cap B_m = \emptyset$, \texttt{Ugly} if $A \setminus B_m$ contains a cycle, and \texttt{Good} otherwise; for randomly sampled start states, we combine these verdicts over all bottom SCCs (including steady states) reachable from the start state.

We then run Algorithm~\ref{alg:monitor} on each (start state, subspace) pair and compare its verdicts with the ground truth.
As shown in Fig.~\ref{fig:monitor}, every query on these networks reaches a conclusive verdict that matches the ground truth.
Timing data (Fig.~\ref{fig:mon-time-small}) shows that most verdicts are computed within $10^{-1}~\mathrm{s}$, and that most of the
hard queries are related to \texttt{budding-yeast-cell-cycle}.
Indeed, this network has a single large attractor that accounts for roughly 90\% of the entire state space, which puts a rather heavy strain on the procedure. This peculiar structure might also explain why simulation times for this network are noticeably higher than those of other small systems (Fig.~\ref{fig:eager-box}).

\subsection*{Monitoring large networks}
For the remaining four networks, we cannot compute the attractors within a time limit of $180~\mathrm{s}$.
Thus, we sampled a single start state at random; we only reject steady states.
We consider again all the $2\card{B}$ subspaces of codimension 1, as well as randomly sampled, distinct subspaces of codimension 2 (10), 3 (10), and 5 (5).
On these networks, the monitor queries easily hit our resource budget. Specifically, we enforce a limit of $10^6$ nodes for each BDD. Raising the limit does not improve the results, as it leads to symbolic operations that time out after $10~\mathrm{s}$. However, we are still able to achieve some conclusive verdicts in every network except \texttt{epithelial}, showing that we may in fact be able to characterize the steady-state behaviour of these networks even in the absence of information about their attractors.
The time required to perform each monitoring query is heavily skewed towards $1~\mathrm{s}$, as a consequence of the large cost of setting up the networks' BDDs; however, on some networks (most notably \texttt{immune-system}) our optimizations may dramatically lower the cost of some monitoring queries.

\subsection*{Code and Data Availability}
Our tool is open-source (\url{https://github.com/lou1306/hoax}).
All networks considered in the experimental evaluation are available on public online repositories
(\url{https://github.com/sybila/biodivine-boolean-models}, \url{https://github.com/hklarner/pyboolnet/tree/master/pyboolnet/repository}).
Code and scripts related to the experiments are also available online (\url{https://github.com/lou1306/hoax-bnets}).

\section{Conclusion}
We provided a formal account of mixed weighted semantics in Boolean networks, and showed that their complex dynamics are in fact amenable to efficient simulation. We also introduced and demonstrated monitoring techniques that allow us to infer the future behaviour of trajectories with respect to any subspace of interest.
Several directions remain open for future research. Our algorithms may readily adapt to mutable weights, which can in turn model complex dependencies between variables. Trivially, one could replace fixed weights $p_i$ or rates $\lambda_i$ with weight or rate functions $p_i(x), \lambda_i(x)$, respectively. This change would not affect the Markov property, and evaluating these functions would only require an $O(\card{U(x)})$ overhead on each state, which would also be amenable to memoization.
On the monitoring side, scaling to larger networks might benefit from better variable ordering strategies and possibly integration with other reasoning techniques such as Boolean satisfiability solving (SAT).

\printbibliography

@inproceedings{DBLP:conf/rv/Stefano25,
    NOaddress = {Graz, Austria},
    series = {{LNCS}},
    title = {Execution and Monitoring of {HOA} Automata with {HOAX}},
    volume = {16087},
    url = {https://doi.org/10.1007/978-3-032-05435-7_3},
    doi = {10.1007/978-3-032-05435-7_3},
    booktitle = {25th {International} {Conference} on {Runtime} {Verification} ({RV})},
    publisher = {Springer},
    author = {Di Stefano, Luca},
    NOeditor = {Könighofer, Bettina and Torfah, Hazem},
    NOmonth = sep,
    year = {2025},
    pages = {44--53},
}

@article{DBLP:journals/scp/EmersonL87,
  title = {Modalities for Model Checking: Branching Time Logic Strikes Back},
  author = {Emerson, E. Allen and Lei, Chin-Laung},
  year = 1987,
  journal = {Science of Computer Programming},
  volume = {8},
  number = {3},
  pages = {275--306},
  doi = {10.1016/0167-6423(87)90036-0}
}

@article{thomas_boolean_1973,
  title = {Boolean Formalization of Genetic Control Circuits},
  author = {Thomas, Ren{\'e}},
  year = 1973,
  journal = {Journal of Theoretical Biology},
  volume = {42},
  number = {3},
  pages = {563--585},
  issn = {00225193},
  doi = {10.1016/0022-5193(73)90247-6},
  urldate = {2026-03-07},
  copyright = {https://www.elsevier.com/tdm/userlicense/1.0/},
  langid = {english}
}

@article{DBLP:journals/bioinformatics/GargCXMM08,
  title = {Synchronous versus Asynchronous Modeling of Gene Regulatory Networks},
  author = {Garg, Abhishek and Di Cara, Alessandro and Xenarios, Ioannis and Mendoza, Luis and De Micheli, Giovanni},
  year = 2008,
  journal = {Bioinformatics},
  volume = {24},
  number = {17},
  pages = {1917--1925},
  doi = {10.1093/bioinformatics/btn336}
}

@article{klarner_pyboolnet_2017,
    title = {{PyBoolNet}: a python package for the generation, analysis and visualization of {{Boolean}} networks},
    volume = {33},
    copyright = {https://academic.oup.com/journals/pages/about\_us/legal/notices},
    issn = {1367-4803, 1367-4811},
    shorttitle = {{PyBoolNet}},
    url = {https://academic.oup.com/bioinformatics/article/33/5/770/2725550},
    doi = {10.1093/bioinformatics/btw682},
    language = {en},
    number = {5},
    urldate = {2026-02-05},
    journal = {Bioinformatics},
    author = {Klarner, Hannes and Streck, Adam and Siebert, Heike},
    NOeditor = {Sahinalp, Cenk},
    month = mar,
    year = {2017},
    pages = {770--772},
}

@article{DBLP:journals/bioinformatics/ShmulevichDKZ02,
  title = {Probabilistic {{Boolean}} Networks: A Rule-Based Uncertainty Model for Gene Regulatory Networks},
  author = {Shmulevich, Ilya and Dougherty, Edward R. and Kim, Seungchan and Zhang, Wei},
  year = 2002,
  journal = {Bioinformatics},
  volume = {18},
  number = {2},
  pages = {261--274},
  doi = {10.1093/bioinformatics/18.2.261}
}

@article{naldi_biolqm_2018,
  title = {{{BioLQM}}: {{A Java Toolkit}} for the {{Manipulation}} and {{Conversion}} of {{Logical Qualitative Models}} of {{Biological Networks}}},
  shorttitle = {{{BioLQM}}},
  author = {Naldi, Aur{\'e}lien},
  year = 2018,
  journal = {Frontiers in Physiology},
  volume = {9},
  pages = {1605},
  issn = {1664-042X},
  doi = {10.3389/fphys.2018.01605},
  urldate = {2026-03-13}
}

@inproceedings{DBLP:conf/cav/BenesBKPS20,
  title = {{{AEON}}: Attractor Bifurcation Analysis of Parametrised {{Boolean}} Networks},
  booktitle = {{CAV}},
  author = {Benes, Nikola and Brim, Lubos and Kadlecaj, Jakub and Pastva, Samuel and \v{S}afr{\'a}nek, David},
  NOeditor = {Lahiri, Shuvendu K. and Wang, Chao},
  series = {{{LNCS}}},
  volume = {12224},
  pages = {569--581},
  publisher = {Springer},
  NOaddress = {Los Angeles, CA, USA},
  doi = {10.1007/978-3-030-53288-8_28},
  year = {2020}
}

@article{DBLP:journals/bioinformatics/BenesBHPSS22,
  title = {{{AEON}}.Py: {{Python}} Library for Attractor Analysis in Asynchronous {{Boolean}} Networks},
  author = {Bene\v{s}, Nikola and Brim, Lubo\v{s} and Huvar, Ond\v{r}ej and Pastva, Samuel and Safr{\'a}nek, David and \v{S}mij{\'a}kov{\'a}, Eva},
  year = 2022,
  journal = {Bioinformatics},
  volume = {38},
  number = {21},
  pages = {4978--4980},
  doi = {10.1093/bioinformatics/btac624}
}

@article{freeman_set_1977,
  title = {A {{Set}} of {{Measures}} of {{Centrality Based}} on {{Betweenness}}},
  author = {Freeman, Linton C.},
  year = 1977,
  journal = {Sociometry},
  volume = {40},
  number = {1},
  eprint = {3033543},
  eprinttype = {jstor},
  pages = {35},
  issn = {00380431},
  doi = {10.2307/3033543},
  urldate = {2026-03-14}
}

@article{DBLP:journals/bioinformatics/WeidnerSWILK21,
  title = {Capturing Dynamic Relevance in {{Boolean}} Networks Using Graph Theoretical Measures},
  author = {Weidner, Felix M. and Schwab, Julian D. and Werle, Silke D. and Ikonomi, Nensi and Lausser, Ludwig and Kestler, Hans A.},
  year = 2021,
  journal = {Bioinformatics},
  volume = {37},
  number = {20},
  pages = {3530--3537},
  doi = {10.1093/bioinformatics/btab277}
}

@inproceedings{DBLP:conf/ismb/FaureNCT06,
  title = {Dynamical Analysis of a Generic {{Boolean}} Model for the Control of the Mammalian Cell Cycle},
  booktitle = {{{ISMB 2006}}},
  NObooktitle = {14th {{International Conference}} on {{Intelligent Systems}} for {{Molecular Biology}} ({{ISMB}})},
  author = {Faur{\'e}, Adrien and Naldi, Aur{\'e}lien and Chaouiya, Claudine and Thieffry, Denis},
  pages = {124--131},
  NOaddress = {Fortaleza, Brazil,},
  doi = {10.1093/bioinformatics/btl210},
  year = {2006}
}

@article{tournier_uncovering_2009,
  title = {Uncovering Operational Interactions in Genetic Networks Using Asynchronous {{Boolean}} Dynamics},
  author = {Tournier, L. and Chaves, M.},
  year = 2009,
  journal = {Journal of Theoretical Biology},
  volume = {260},
  number = {2},
  pages = {196--209},
  issn = {00225193},
  doi = {10.1016/j.jtbi.2009.06.006},
  urldate = {2026-03-17},
  langid = {english}
}

@article{DBLP:journals/bmcbi/LiAGQ25,
  title = {{{LM-Merger}}: A Workflow for Merging Logical Models with an Application to Gene Regulatory Network Models},
  author = {Li, Luna Xingyu and Aguilar, Boris and Gennari, John H. and Qin, Guangrong},
  year = 2025,
  journal = {BMC Bioinformatics},
  volume = {26},
  number = {1},
  pages = {178},
  doi = {10.1186/s12859-025-06212-2}
}

@article{DBLP:journals/bmcbi/FaureCCT07,
  title = {Logical Modelling and Analysis of the Budding Yeast Cell Cycle},
  author = {Faur{\'e}, Adrien and Chaouiya, Claudine and Ciliberto, Andrea and Thieffry, Denis},
  year = 2007,
  journal = {BMC Bioinformatics},
  volume = {8},
  number = {S-8},
  url = {http://www.biomedcentral.com/1471-2105/8/S8/P1}
}

@article{plaugher_modeling_2021,
  title = {Modeling the {{Pancreatic Cancer Microenvironment}} in {{Search}} of {{Control Targets}}},
  author = {Plaugher, Daniel and Murrugarra, David},
  year = 2021,
  journal = {Bulletin of Mathematical Biology},
  volume = {83},
  number = {11},
  pages = {115},
  issn = {0092-8240, 1522-9602},
  doi = {10.1007/s11538-021-00937-w},
  urldate = {2026-03-17},
  langid = {english}
}

@inproceedings{DBLP:conf/cmsb/MizeraP0Y18,
  title = {{{ASSA-PBN}} 3.0: Analysing Context-Sensitive Probabilistic {{Boolean}} Networks},
  NObooktitle = {16th International Conference on Computational Methods in Systems Biology ({{CMSB}})},
  booktitle = {{{CMSB 2018}}},
  author = {Mizera, Andrzej and Pang, Jun and Qu, Hongyang and Yuan, Qixia},
  NOeditor = {Ceska, Milan and Safr{\'a}nek, David},
  series = {{LNCS}},
  volume = {11095},
  pages = {277--284},
  publisher = {Springer},
  NOaddress = {Brno, Czech Republic},
  doi = {10.1007/978-3-319-99429-1_16},
  year = {2018}
}

@article{DBLP:journals/tosem/BauerLS11,
  title = {Runtime Verification for {{LTL}} and {{TLTL}}},
  author = {Bauer, Andreas and Leucker, Martin and Schallhart, Christian},
  year = 2011,
  journal = {ACM Transactions on Software Engineering and Methodology},
  volume = {20},
  number = {4},
  pages = {14:1-14:64},
  doi = {10.1145/2000799.2000800}
}

@article{DBLP:journals/tc/Akers78,
  title = {Binary Decision Diagrams},
  author = {Akers Jr., Sheldon B.},
  year = 1978,
  journal = {IEEE Transactions on Computers},
  volume = {27},
  number = {6},
  pages = {509--516},
  doi = {10.1109/TC.1978.1675141},
  bibsource = {dblp computer science bibliography, https://dblp.org}
}

@inproceedings{DBLP:conf/tacas/HusungDHK24,
  title = {{{OxiDD}} - A Safe, Concurrent, Modular, and Performant Decision Diagram Framework in {{Rust}}},
  NObooktitle = {30th {{International Conference}} on {{Tools}} and {{Algorithms}} for the {{Construction}} and {{Analysis}} of {{Systems}} ({{TACAS}})},
  booktitle = {{TACAS 2024}},
  author = {Husung, Nils and Dubslaff, Clemens and Hermanns, Holger and K{\"o}hl, Maximilian A.},
  NOeditor = {Finkbeiner, Bernd and Kov{\'a}cs, Laura},
  year = {2024},
  NOseries = {{{LNCS}}},
  NOvolume = {14572},
  NOpages = {255--275},
  publisher = {Springer},
  doi = {10.1007/978-3-031-57256-2_13}
}

@article{DBLP:journals/bmcsb/HelikarKMBRMWSLR12,
  title = {The Cell Collective: Toward an Open and Collaborative Approach to Systems Biology},
  author = {Helikar, Tom{\'a}s and Kowal, Bryan M. and McClenathan, Sean and Bruckner, Mitchell and Rowley, Thaine W. and Madrahimov, Alex and Wicks, Benjamin and Shrestha, Manish and Limbu, Kahani and Rogers, Jim A.},
  year = 2012,
  journal = {BMC Systems Biology},
  volume = {6},
  pages = {96},
  doi = {10.1186/1752-0509-6-96}
}

@article{taoma_boolean_2024,
  title = {Boolean Modeling of Breast Cancer Signaling Pathways Uncovers Mechanisms of Drug Synergy},
  author = {Taoma, Kittisak and Ruengjitchatchawalya, Marasri and Liangruksa, Monrudee and Laomettachit, Teeraphan},
  NOeditor = {Datta, Aniruddha},
  year = 2024,
  journal = {PLOS ONE},
  volume = {19},
  number = {2},
  pages = {e0298788},
  issn = {1932-6203},
  doi = {10.1371/journal.pone.0298788},
  urldate = {2026-11-01},
  langid = {english}
}

@article{tsirvouli_middle-out_2020,
  title = {A Middle-Out Modeling Strategy to Extend a Colon Cancer Logical Model Improves Drug Synergy  in Epithelial-Derived Cancer Cell Lines},
  author = {Tsirvouli, Eirini and Tour{\'e}, Vasundra and Niederdorfer, Barbara and V{\'a}zquez, Miguel and Flobak, {\AA}smund and Kuiper, Martin},
  year = 2020,
  journal = {Frontiers in Molecular Biosciences},
  volume = {7},
  pages = {502573},
  issn = {2296-889X},
  doi = {10.3389/fmolb.2020.502573},
  urldate = {2026-11-01}
}

@article{DBLP:journals/bmcsb/StollVBC12,
  title = {Continuous Time Boolean Modeling for Biological Signaling: Application of {{Gillespie}} Algorithm},
  author = {Stoll, Gautier and Viara, Eric and Barillot, Emmanuel and Calzone, Laurence},
  year = 2012,
  journal = {BMC Syst. Biol.},
  volume = {6},
  pages = {116},
  doi = {10.1186/1752-0509-6-116}
}

@article{gomez_tejeda_zanudo_network_2017,
  title = {A Network Modeling Approach to Elucidate Drug Resistance Mechanisms and Predict Combinatorial Drug Treatments in Breast Cancer},
  author = {G{\'o}mez Tejeda Za{\~n}udo, Jorge and Scaltriti, Maurizio and Albert, R{\'e}ka},
  year = 2017,
  journal = {Cancer Convergence},
  volume = {1},
  number = {1},
  pages = {5},
  issn = {2366-6196},
  doi = {10.1186/s41236-017-0007-6},
  urldate = {2026-11-06},
  langid = {english}
}

@article{kauffman_homeostasis_1969,
  title = {Homeostasis and Differentiation in Random Genetic Control Networks},
  author = {Kauffman, Stuart},
  year = 1969,
  journal = {Nature},
  volume = {224},
  number = {5215},
  pages = {177--178},
  issn = {0028-0836, 1476-4687},
  doi = {10.1038/224177a0},
  urldate = {2024-05-28},
  copyright = {http://www.springer.com/tdm},
  langid = {english}
}

@inproceedings{DBLP:conf/compos/BerezinCC97,
  title = {Compositional Reasoning in Model Checking},
  NObooktitle = {International Symposium on Compositionality ({{COMPOS}})},
  booktitle = {{COMPOS 1997}},
  author = {Berezin, Sergey and Campos, S{\'e}rgio Vale Aguiar and Clarke, Edmund M.},
  NOeditor = {{de Roever}, Willem P. and Langmaack, Hans and Pnueli, Amir},
  year = 1997,
  NOseries = {{LNCS}},
  NOvolume = {1536},
  NOpages = {81--102},
  publisher = {Springer},
  doi = {10.1007/3-540-49213-5_4}
}

@inproceedings{DBLP:conf/fm/PnueliZ06,
  title = {{{PSL}} Model Checking and Run-Time Verification Via Testers},
  NObooktitle = {14th International Symposium on {{Formal Methods}} ({{FM}})},
  booktitle = {{{FM 2006}}},
  author = {Pnueli, Amir and Zaks, Aleksandr},
  editor = {Misra, Jayadev and Nipkow, Tobias and Sekerinski, Emil},
  series = {{{LNCS}}},
  volume = {4085},
  pages = {573--586},
  publisher = {Springer},
  NOaddress = {Hamilton, Canada},
  doi = {10.1007/11813040_38},
  year = {2006}
}

@article{pauleve_reconciling_2020,
  title = {Reconciling Qualitative, Abstract, and Scalable Modeling of Biological Networks},
  author = {Paulev{\'e}, Lo{\"i}c and Kol{\v c}{\'a}k, Juri and Chatain, Thomas and Haar, Stefan},
  year = 2020,
  journal = {Nature Communications},
  volume = {11},
  number = {1},
  pages = {4256},
  issn = {2041-1723},
  doi = {10.1038/s41467-020-18112-5},
  urldate = {2026-02-16},
  langid = {english}
}

@incollection{buechi_symposium_1966,
  title = {Symposium on {{Decision Problems}}: {{On}} a {{Decision Method}} in {{Restricted Second Order Arithmetic}}},
  shorttitle = {Symposium on {{Decision Problems}}},
  booktitle = {Studies in {{Logic}} and the {{Foundations}} of {{Mathematics}}},
  author = {B{\"u}chi, J. Richard},
  year = 1966,
  NOvolume = {44},
  NOpages = {1--11},
  publisher = {Elsevier},
  doi = {10.1016/S0049-237X(09)70564-6},
  urldate = {2026-05-20},
  copyright = {https://www.elsevier.com/tdm/userlicense/1.0/},
  isbn = {978-0-8047-0096-2},
  langid = {english}
}

@article{DBLP:journals/dm/ChandraM78,
  title = {On the Number of Prime Implicants},
  author = {Chandra, Ashok K. and Markowsky, George},
  year = 1978,
  journal = {Discret. Math.},
  volume = {24},
  number = {1},
  pages = {7--11},
  doi = {10.1016/0012-365X(78)90168-1}
}

\end{document}